\documentclass{article} 
\usepackage{iclr2027_conference,times}

\usepackage{amsmath,amsfonts,bm}

\def\eqref#1{equation~\ref{#1}}

\def\1{\bm{1}}

\def\vs{{\bm{s}}}

\DeclareMathAlphabet{\mathsfit}{\encodingdefault}{\sfdefault}{m}{sl}
\SetMathAlphabet{\mathsfit}{bold}{\encodingdefault}{\sfdefault}{bx}{n}

\usepackage{fancyhdr}
\usepackage{stfloats}
\fnbelowfloat
\usepackage{hyperref}
\usepackage{url}

\usepackage[utf8]{inputenc} 
\usepackage[T1]{fontenc}    
\usepackage{hyperref}       
\usepackage{url}            
\usepackage{booktabs}       
\usepackage{amsfonts}       
\usepackage{dsfont} 
\usepackage{titletoc}
\usepackage{nicefrac}       
\usepackage{microtype}      
\usepackage{xcolor}         

\usepackage{multirow}
\usepackage{graphicx}
\usepackage{subcaption}
\usepackage{enumitem}
\usepackage{colortbl}
\usepackage{float}
\usepackage{wrapfig}
\usepackage{kotex}
\usepackage{wrapfig}
\usepackage{xspace}
\usepackage{fontawesome5}
\definecolor{linknavy}{RGB}{25,25,112}
\definecolor{globeblue}{RGB}{65,105,225}

\usepackage{algorithm}
\usepackage{algpseudocode}   
\usepackage{amssymb}         
\usepackage{pifont}

\newcommand{\method}{\mbox{\textsc{QueEn}}\xspace}

\makeatletter
\DeclareRobustCommand\onedot{\futurelet\@let@token\@onedot}
\def\@onedot{\ifx\@let@token.\else.\null\fi\xspace}

\def\eg{\emph{e.g}\onedot} 
\def\ie{\emph{i.e}\onedot} 
 
 \def\vs{\emph{vs}\onedot}

\makeatother

\newcommand{\cmark}{\textcolor{green!60!black}{\ding{51}}}
\newcommand{\xmark}{\textcolor{red!70!black}{\ding{55}}}

\title{\method: Query Enrichment for KV Cache Eviction in Long Reasoning}

\author{%
{\bfseries
Hyunwoo Je \quad
Daechul Ahn \quad
Jonghyun Choi\thanks{JC is with ECE, ASRI and IPAI in SNU and a corresponding author.}
}\\[0.4em]
Seoul National University\\[0.2em]
\texttt{\{hyunwoo.je, daechulahn, jonghyunchoi\}@snu.ac.kr}
}

\iclrfinalcopy 
\begin{document}

\maketitle
\pagestyle{fancy}
\fancyhf{}
\fancyhead[L]{\small Preprint}
\fancyfoot[C]{\thepage}
\renewcommand{\headrulewidth}{0.4pt}
\setlength{\headheight}{14pt}
\thispagestyle{fancy}

\begin{abstract}
Key-value (KV) cache eviction alleviates the memory bottleneck of long-reasoning inference by selectively retaining important KV pairs.
Most eviction methods score each cached KV pair by the attention it receives from the queries of the most recent tokens.
However, these scores can undervalue KV pairs that future decoding still needs, since the queries cover only recent context and, under causal masking, each cannot see later tokens in the window.
To address these limitations, we propose {\textbf{Que}ry \textbf{En}richment} (\textbf{\method}), a training-free method that refines the queries of the most recent tokens so that each reflects all of them (\emph{intra-window refinement}), and reuses refined queries from earlier reasoning and the input prompt (\emph{cross-context reuse}), with additional \emph{batch-scalable reuse scheduling}, which reduces the peak GPU memory of the reused queries for higher-throughput serving.
On three long-reasoning benchmarks, the proposed \method consistently outperforms existing eviction methods. Especially on LiveCodeBench, it matches full-KV accuracy with $\mathbf{5.2\times}$ less KV memory and $\mathbf{4.1\times}$ higher throughput.
\end{abstract}

\begin{center}
\vspace{-0.6em}
{\hypersetup{pdfborder={0 0 0}}%
\href{https://github.com/snumprlab/queen}{\faGithub\ \textbf{\textcolor{linknavy}{Code}}}%
\hspace{1.5em}\textbar\hspace{1.5em}%
\href{https://hyunwoo-je.github.io/projects/queen/}{\textcolor{globeblue}{\faGlobe}\ \textbf{\textcolor{linknavy}{Website}}}}
\end{center}


\begin{figure}[b]
\centering 
\vspace{-1em}
    \includegraphics[width=1.0\textwidth]{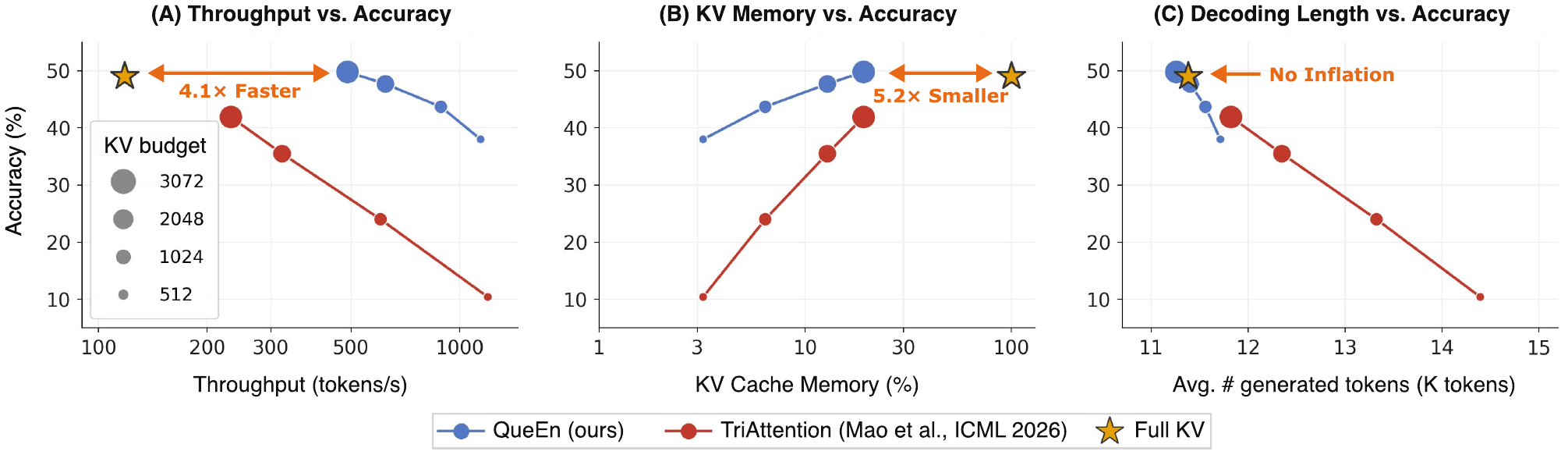}
\vspace{-2em}
\caption{\textbf{Accuracy--efficiency trade-offs on LiveCodeBench} (Qwen3-8B). At the accuracy of Full KV, \method \textbf{(A)} achieves $\mathbf{4.1\times}$ higher decoding throughput, \textbf{(B)} uses a $\mathbf{5.2\times}$ smaller KV cache, and \textbf{(C)} exhibits less decoding-length inflation~\citep{skipkv2026} under compression.}
\label{fig:tradeoff}
\vspace{-0.5em}
\end{figure}

\section{Introduction}
\label{sec:intro}

Large language models (LLMs) are increasingly deployed in long-context settings, such as chain-of-thought reasoning~\citep{wei2022cot, deepseek2025r1}, retrieval-augmented generation~\citep{lewis2020rag}, and multi-document reasoning~\citep{yang2018hotpotqa}, where the lengths of reasoning tokens can extend to tens of thousands (referred to as `long reasoning').
At such lengths, the key-value (KV) cache becomes a major memory and bandwidth bottleneck at inference~\citep{pope2023scaling}, motivating research on KV cache eviction, which reduces memory usage by selectively retaining important tokens under a fixed memory budget~\citep{li2024snapkv,zhang2024h2o,rkv2024}.

Following prior work that views attention over the KV cache as retrieval~\citep{retrievalattention2025}, we frame token selection for KV cache eviction as a retrieval problem; the KV cache serves as the corpus, and the goal is to retrieve the KV pairs likely to be needed during future decoding.
Under this framing, eviction consists of three components: (1) the query used for scoring (\eg, the observation-window queries~\citep{li2024snapkv}), (2) the signals from the cached entries (\ie, keys and values) used to assess relevance, and (3) the ranking strategy that determines which KV pairs are retained.
Prior work has primarily focused on the latter two; (2) exploiting signals from the cached entries~\citep{rkv2024,keydiff2025,vatp2024} and (3) advancing ranking strategies~\citep{adakv2025,pyramidkv2024,chunkkv2024}.
But the query is what defines the importance of each KV pair~\citep{retrievalattention2025}. 
If it fails to assess the importance of a pair correctly, the pair can be evicted even though later decoding needs it.
Here, we focus on revising or enriching the query with useful information for selecting KV pairs needed for future decoding.

\begin{figure}[t]
\centering
\includegraphics[width=1.0\textwidth]{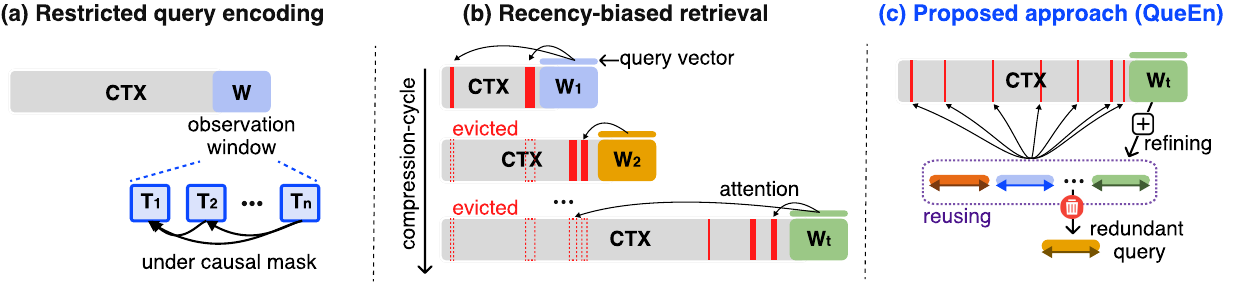}
\caption{\textbf{Two limitations of observation-window scoring, and proposed \method.}
\textbf{(a)} The observation window $W$ (tokens $T_1\!\dots\!T_n$) sits at the tail of the cached context (CTX).
Under causal masking, the representation of each window token $T_i$ is limited to its prefix context~\citep{springer2024echo}.
\textbf{(b)} At each compression cycle, only the recent window provides query vectors ($W_1,\dots,W_t$, each color marks the local context covered in that cycle). The retrieval is biased toward the recent context; KV pairs from past contexts (\textcolor{red}{red-filled box}) needed later may be evicted (\textcolor{red}{dashed red box}).
\textbf{(c)} \method enriches the scoring query by \emph{refining} the query vectors of the current window $W_t$ by incorporating the completed window context and \emph{reusing} diverse past-window and question queries, discarding the most redundant query by diversity selection (yellow box).}
\label{fig:motivation}
\vspace{-1em}
\end{figure}

To score KV pairs by query, recent eviction methods use the query vectors of the most recent tokens, \ie, an \emph{observation window} at the sequence tail~\citep{li2024snapkv,pyramidkv2024,chunkkv2024,adakv2025,rkv2024}.
While simple and widely adopted, this observation-window query has two limitations.
First, causal masking restricts the information that each query can encode.
Under causal masking, the query vector of each token in the window is conditioned only on its prefix context and cannot incorporate information that appears later in the window~\citep{springer2024echo} (Fig.~\ref{fig:motivation}-(a)), limiting retrieval effectiveness~\citep{llm2vec2024,nvembed2025,causal2vec2026}.
Second, the observation-window query is semantically biased toward recent context.
As the window query contains only the most recent tokens, the resulting scores favor recent KV pairs and may undervalue information from earlier contexts~\citep{zhang2025lazyeviction}.
Since eviction is repeated throughout decoding, KV pairs from earlier contexts that are needed for subsequent decoding can be progressively evicted (Fig.~\ref{fig:motivation}-(b)), degrading performance~\citep{dynts2026,zhang2025lazyeviction}.

To address these limitations, we propose to enrich the scoring queries by refining them with the completed window context and reusing refined queries from earlier contexts, called \textbf{\method} (\emph{\textbf{Que}ry \textbf{En}richment}), a training-free method for KV cache eviction (Fig.~\ref{fig:motivation}-(c)).
\method consists of two components;
(1) \emph{intra-window refinement} encodes the window again after it is encoded~\citep{springer2024echo}, so that the query vector of each token in the window incorporates the full window context rather than only its prefix.
(2) \emph{cross-context reuse} extends query coverage beyond the recent window by retaining refined queries from past windows, selected layer-wise for diversity to cover distinct local contexts, together with the question query to preserve the global reasoning objective.
To make query reuse practical, we further propose \emph{batch-scalable reuse scheduling}, which reduces the peak GPU memory incurred by the reused queries for higher-throughput serving.

We empirically validate \method across three long-reasoning benchmarks~\citep{aime2025,lightman2023letsverify,jain2025livecodebench}, using Qwen3 reasoning models (1.7B to 14B).
\method consistently outperforms existing methods across all benchmarks, with the gap widening as the budget tightens.
In particular, on LiveCodeBench~\citep{jain2025livecodebench}, \method matches the uncompressed model's accuracy at $\mathbf{5.2\times}$ less KV memory and $\mathbf{4.1\times}$ higher throughput, while avoiding the decoding-length inflation induced by compression~\citep{skipkv2026} (Fig.~\ref{fig:tradeoff}).
%


\section{Related Work}
\label{sec:related}

\vspace{-0.5em}\paragraph{KV cache eviction.}
The mainstream approach to KV cache eviction, \emph{observation-window scoring}~\citep{li2024snapkv}, scores cached tokens by the attention they receive from the queries in a short window at the sequence tail.
Subsequent work leverages key-value information in scoring, via key-similarity selection~\citep{keydiff2025} and value-based corrections~\citep{vatp2024}, or advances the ranking strategy, via budget allocation across attention heads and layers~\citep{adakv2025,pyramidkv2024}, and chunk-level selection~\citep{chunkkv2024}.
Few works act on the query itself; LookaheadKV~\citep{lookaheadkv2026} predicts future attention with learned lookahead modules.
With reasoning models generating tens of thousands of tokens~\citep{deepseek2025r1}, the KV cache must be compressed repeatedly during decoding.
Observation-window methods, such as R-KV~\citep{rkv2024} and RPC~\citep{rpc2025}, evaluate token importance each cycle from the recent window alone, so their scoring stays biased toward recent context, and a token important in past cycles can be evicted even though it is re-attended later~\citep{zhang2025lazyeviction}.
BeaconKV~\citep{beaconkv2026} mitigates this by maintaining beacon queries as representatives of anticipated future queries.
TriAttention~\citep{triattention2026} replaces observation-window scoring altogether with trigonometric key scoring.
\method instead refines the queries so that they incorporate the completed window context, and reuses these refined queries to cover past reasoning contexts and the reasoning objective.
Appendix~\ref{app:beaconkv} compares \method with BeaconKV, the closest query-based baseline, in detail.

\vspace{-0.5em}\paragraph{Retrieval over KV cache.}
Retrieval-based methods instead treat the KV cache as a searchable corpus, offloading it to host memory and fetching the query-relevant subset to the GPU at each decoding step, which avoids irreversible eviction but makes the limited host-to-GPU bandwidth a new bottleneck at every decoding step~\citep{arkvale2024,retrievalattention2025,shadowkv2025}.
Such retrieval's quality hinges on the query: the better the query, the better the retrieval~\citep{infinigen2024}.
\method brings this query-centric retrieval view to the eviction setting, deciding what to retain with an enriched query.

\vspace{-0.5em}\paragraph{Enhancing token representations in decoder-only LLMs.}
Causal masking limits each token representation to its prefix, which is known to limit embedding and retrieval quality~\citep{llm2vec2024,nvembed2025}.
Prior work overcomes this limitation by removing the causal mask with additional training~\citep{llm2vec2024,nvembed2025} or, without training, by repeating the input so that repeated tokens attend to the entire original sequence~\citep{springer2024echo,xu2024rereading}.
\method repurposes repetition for KV cache eviction, using it to refine the query vectors that score the cached keys rather than to obtain text embeddings or to enhance reasoning performance.


\section{Approach}
\label{sec:method}

\subsection{Preliminaries}
\label{sec:method:setup}
During long chain-of-thought reasoning with LLMs, the KV cache grows with the decoding length, making it a major memory bottleneck~\citep{rkv2024}.
Under a fixed memory budget $B$, KV cache eviction~\citep{scissorhands2023} has been proposed to address this bottleneck by periodically discarding less important KV pairs.
To determine which KV pairs to retain, most eviction methods assign importance scores to cached entries using a scoring query and evict the lower-scoring KV pairs.
A common approach is \emph{observation-window scoring}, which uses queries from a window $W$ of size $E$ at the sequence tail~\citep{li2024snapkv,pyramidkv2024,adakv2025}.
Following this approach, for layer $\ell\in\{1,\dots,L\}$ and attention head $h\in\{1,\dots,H\}$, we define the importance scores $s_{\ell,h}$ of the cached keys as the maximum attention each key receives from the query vectors in $W$:
\begin{equation}
A_{\ell,h} = \mathrm{softmax}\big(Q_{\ell,h}\,K_{\ell,h}^\top/\sqrt{d}\big) \in \mathbb{R}^{E\times N},
\qquad
s_{\ell,h} = \max_{i=1,\dots,E}\, A_{\ell,h}[i,:] \in \mathbb{R}^{N},
\label{eq:baseline-score}
\end{equation}
where $A_{\ell,h}$ denotes the attention matrix, $Q_{\ell,h}\in\mathbb{R}^{E\times d}$ and $K_{\ell,h}\in\mathbb{R}^{N\times d}$ are the window query vectors and cached key vectors, $d$ is the head dimension, and $N$ is the number of cached keys.
The eviction is governed by query vectors $Q$ from the observation window $W$.
As discussed in Sec.~\ref{sec:intro}, however, these queries are limited by causal masking and biased toward recent context.

\subsection{\method: Enriching the Scoring Queries}
\label{sec:method:pool}

\begin{figure}[t]
\centering
\includegraphics[width=1.0\textwidth]{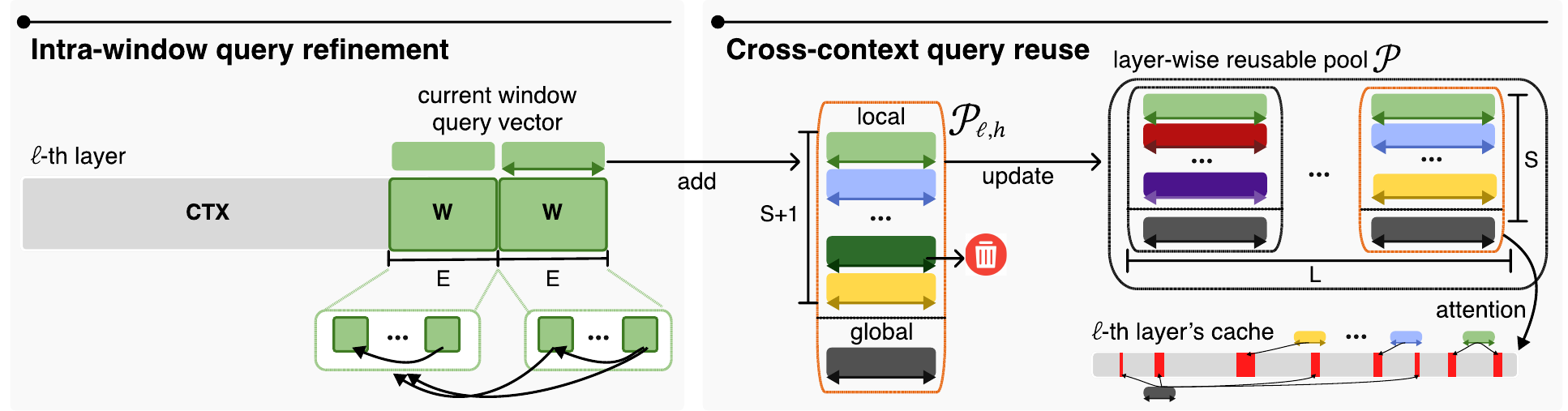}
\caption{\textbf{Overview of \method.}
\textbf{Left} (\emph{intra-window query refinement}): the $E$ tokens of the window $W$ are repeated at the tail of the cached context (CTX), so each refined query attends to the whole window.
\textbf{Right} (\emph{cross-context query reuse}): the pool $\mathcal{P}_{\ell,h}$ holds $S$ past-window queries (local), dropping the most redundant one when they reach $S{+}1$, and the question query (global) that is always retained; the pooled queries score the cache, and the highest-scoring KV pairs (red) are retained.}
\label{fig:pool}
\vspace{-0.5em}
\end{figure}

We address the limitations by proposing \emph{intra-window refinement} (Sec.~\ref{subsubsec:intra_refine}), which incorporates the completed window context, and \emph{cross-context reuse} (Sec.~\ref{subsubsec:cross_reuse}), which extends query coverage beyond the recent context. 
We then describe how the enriched queries are used for eviction (Sec.~\ref{subsubsec:eviction}).

\subsubsection{Intra-window Query Refinement}
\label{subsubsec:intra_refine}

The first limitation is caused by causal masking, which restricts query token representation to its prefix context, preventing it from incorporating information revealed later.
To address this, we first propose augmenting each query with the full window context, called \emph{intra-window query refinement}.
For each query ${q}^{W}_{\ell}$, at each compression step, we feed the $E$ tokens of the observation window $W$ again as fixed inputs to the LLM immediately after the original window and process them in a single additional forward pass (Fig.~\ref{fig:pool}-left).
Then, we extract the refined window query vectors $\tilde{q}^{W}_{\ell} \in \mathbb{R}^{H\times E\times d}$ at each layer $\ell$, which hold one query vector per head over the $E$ window tokens.
Because the repeated window is positioned after the original one, each refined query can attend to the entire original window, allowing `bidirectional-like' encoding without architectural changes or fine-tuning~\citep{springer2024echo,xu2024rereading}.
We retain only these refined queries for scoring and discard the keys and values the refinement produces.
Since the refinement processes a small window of $E$ tokens in a single parallel forward pass, it adds only modest overhead (Sec.~\ref{sec:eff-robust}).

\subsubsection{Cross-context Query Reuse}
\label{subsubsec:cross_reuse}

The second limitation is caused by scores relying only on queries from the recent window, which biases the retrieval toward recent context.
As a result, KV pairs relevant to earlier contexts may be undervalued~\citep{zhang2025lazyeviction}.
We address this by reusing earlier queries to preserve the KV pairs relevant to past reasoning steps and to the input question, which we call \emph{cross-context query reuse}.
Specifically, we reuse refined \emph{past-window queries} $\tilde{q}^{W}$ to cover earlier reasoning steps and refined \emph{question queries} $\tilde{q}^{Q}$ to anchor the retrieval to the problem being solved.
At each layer $\ell$ and head $h$, we maintain these queries in a reusable \emph{query pool} $\mathcal{P}_{\ell,h}$ for attention scoring (Fig.~\ref{fig:pool}-Right):
\begin{equation}
\mathcal{P}_{\ell,h}
=
\{\tilde{q}^{W}_{\ell,h,j}\}_{j=1}^{S}
\cup
\{\tilde{q}^{Q}_\ell,h\},
\end{equation}
where $S$ is the maximum number of retained past windows and $j$ indexes them.
The selection of which windows to retain is performed per layer and shared across heads, while each head keeps its own query vectors for the selected windows.

(i)~\textit{Past-window queries.}
To cover the local contexts of individual reasoning steps, we add the current refined window query $\tilde{q}^{W}_{\ell}$ to the pool $\mathcal{P}_{\ell,h}$ at each compression cycle.
As this pool grows over cycles, we limit its size to $S$ through \emph{layer-wise diversity selection}.
Because each layer represents the same window query differently, queries that are diverse at one layer may not be diverse at another, so we apply it independently at each layer.
Specifically, we represent each pooled window query $\tilde{q}^{W}_{\ell,j}$ by its mean vector $\bar{x}_{\ell,j}$ over the $E$ tokens of the window.
To decide which window query to drop, we define the redundancy $r_\ell(j)$ as the total cosine similarity of $\bar{x}_{\ell,j}$ to the others, averaged over heads:
\begin{equation}
\bar{x}_{\ell,j} = \frac{1}{E}\sum_{t=1}^{E} \tilde{q}^{W}_{\ell,j}[:,t,:] \in \mathbb{R}^{H\times d},
\qquad
r_\ell(j) = \frac{1}{H}\sum_{h=1}^{H}\sum_{j' \in [1:S+1] \setminus \{j\}}\cos\!\big(\bar{x}_{\ell,j,h},\,\bar{x}_{\ell,j',h}\big) \in \mathbb{R}.
\label{eq:redundancy}
\end{equation}

When a new window query makes the pool reach $S{+}1$, we compute $r_\ell(j)$ over these $S{+}1$ window queries and drop the one with the largest $r_\ell(j)$ at each layer (Fig.~\ref{fig:pool}-right).

(ii)~\textit{Question query.}
The question states what the answer must satisfy and remains the single global objective of the entire reasoning trace, so the retrieval should be guided by it throughout decoding.
However, the window queries alone cannot provide this global view, since each of them only reflects a local reasoning step.
We therefore refine the query vectors of the question tokens at the first compression cycle and add them, $\tilde{q}^{Q}_{\ell}$, to the pool $\mathcal{P}_{\ell,h}$, retaining them throughout decoding without diversity selection.
Since multi-step reasoning revisits KV pairs from many earlier reasoning steps~\citep{zhang2025lazyeviction}, we apply a \emph{single-KV restriction}: each question-token query retains at most one KV pair, its highest-scoring one, so that the window queries can retain more KV pairs from the long reasoning trace.

\vspace{-0.5em}\paragraph{Batch-scalable reuse scheduling.}
While reusing past queries provides access to earlier context, it also increases peak GPU memory for storing both the query pools and the query-by-key attention matrix.
This overhead grows with batch size, limiting the larger batches needed for higher-throughput inference~\citep{kwon2023vllm}.
To address this limitation, we propose \emph{batch-scalable reuse scheduling}, which keeps the query pools in host memory and fetches them to the GPU only when needed for scoring.
The fetched queries then score the cache in tiles~\citep{flashattention}, with only the current tile's attention matrix kept on the GPU.
This tiling is exact; since each key's score in Eq.~\ref{eq:baseline-score} is a maximum over queries, taking the running maximum across tiles yields the same scores as processing the full pool at once while reducing peak memory during compression.
Although query fetching and tiled scoring add modest overhead during compression, the reduction in peak memory allows larger batch sizes, thus improving end-to-end throughput (empirical validation in Sec.~\ref{sec:eff-robust}).

\subsubsection{Evicting KV pairs with Enriched Queries}
\label{subsubsec:eviction}
After intra-window refinement and cross-context reuse, the scoring queries consist of three groups; (1) the refined queries of the current window, (2) the refined queries retained from past windows (covering earlier reasoning steps), and (3) the queries of the input question (preserving the problem being solved).
We stack these queries into $\mathcal{P}_{\ell,h}$ and compute the importance scores $\mathbf{s}_{\ell,h}$ in Eq.~\ref{eq:baseline-score} by replacing the observation-window queries $Q_{\ell,h}$ with $\mathcal{P}_{\ell,h}$.
Following prior work~\citep{kvzip2025}, we then rank all KV pairs globally across layers, heads, and positions by these scores and retain the highest-scoring pairs within budget $B$.
The full algorithm is provided in Appendix~\ref{app:algorithm}.


\section{Experiments}
\label{sec:exp}

\subsection{Setups}
\label{sec:setup}

\vspace{-0.5em}\paragraph{Baselines and benchmarks.}
We compare against several baselines, including SnapKV~\citep{li2024snapkv}, R-KV~\citep{rkv2024}, BeaconKV~\citep{beaconkv2026}, and TriAttention~\citep{triattention2026}, of which only TriAttention requires offline calibration.
We use their official implementations with the recommended hyperparameters (Appendix~\ref{app:expdetails}).
We evaluate all methods on three reasoning-capable Qwen3 models~\citep{qwen3} at different scales: Qwen3-1.7B, Qwen3-8B, and Qwen3-14B.
We use three long-reasoning benchmarks: AIME~2025~\citep{aime2025} and MATH500~\citep{lightman2023letsverify} for mathematical reasoning, and LiveCodeBench~\citep{jain2025livecodebench} for code generation.


\vspace{-0.5em}\paragraph{Implementation details.}
\method has two hyperparameters, the refinement window length $E$ and the pool size $S$; we set $E{=}32$ and $S{=}8$ in all experiments and analyze sensitivity to these choices in Sec.~\ref{sec:eff-robust}.
The tile size of batch-scalable reuse scheduling is set to $64$ (tile-width analysis in Appendix~\ref{app:scoring-tiling}).
All methods compress the entire cache, input prompt included, to the same target budget $B$ every $256$ generated tokens, following~\citet{foresightkv2026}, except BeaconKV, which uses its original ratio-based schedule.
Following prior work~\citep{triattention2026}, all generations use the same temperature $0.6$ and top-$p$ $0.95$, and each AIME problem is sampled 8 times with the average pass rate reported; MATH500 and LiveCodeBench are generated once per problem.
The maximum generation length is 32K tokens for AIME and 16K for MATH500 and LiveCodeBench.
All experiments are conducted on a single NVIDIA A6000 48\,GB GPU.
The full experimental setup is in Appendix~\ref{app:expdetails}.


\subsection{Results}

\begin{figure}[t]
\centering
\def\mainfigw{1.0}
\includegraphics[width=\mainfigw\textwidth]{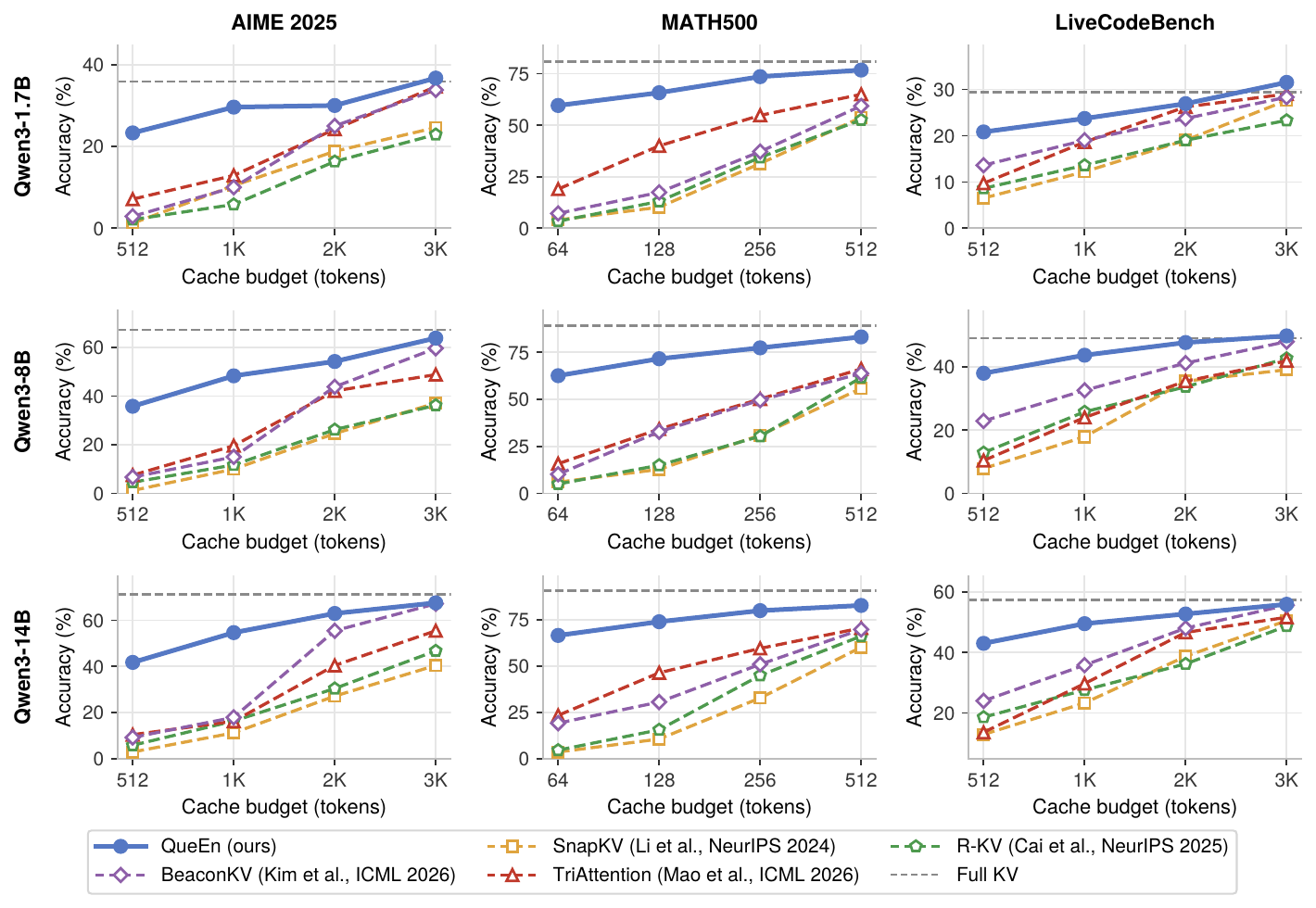}
\vspace{-1em}
\caption{\textbf{\method compared with SoTA eviction methods across various KV cache budgets.}}
\vspace{-1.5em}
\label{fig:decoding}
\end{figure}

Figure~\ref{fig:decoding} reports accuracy across KV cache budgets on AIME~2025, MATH500, and LiveCodeBench for all three Qwen3 models.
Our proposed \method consistently achieves the best compression performance across all budgets on both math and coding benchmarks.
Its advantage is particularly pronounced under tighter budgets, \eg, reaching a $46.8$ percentage-point gain over the strongest baseline, TriAttention, on MATH500 with Qwen3-8B at a 64-token budget.
The same trend holds across additional backbones, including DeepSeek-R1 distilled models, Llama-8B, and Qwen-7B, where \method again performs best at nearly every budget (full results in Appendix~\ref{app:additional}).
We attribute these gains to the two query enrichments. 
Intra-window refinement incorporates the completed window context for more informative KV selection, while cross-context reuse extends query coverage beyond the recent window, preserving KV pairs relevant to the local contexts of earlier reasoning steps and to the global reasoning objective.




\subsection{Ablation Studies}
\label{sec:ablation}
\begin{wraptable}{r}{0.4\textwidth}
\centering
\vspace{-\baselineskip}
\caption{\textbf{Component ablation.}}
\label{tab:ablation}
\footnotesize
\setlength{\tabcolsep}{6pt}
\begin{tabular}{cc cc}
\toprule
Refine & Reuse & MATH500 & LCB \\
\midrule
\cmark   & \cmark & \textbf{71.6} & \textbf{44.4} \\
\xmark   & \cmark & 62.4 & 34.8 \\
\cmark   & \xmark   & 11.0 & 22.9 \\
\xmark   & \xmark   & 10.4 & 21.1 \\
\bottomrule
\end{tabular}
\vspace{-\baselineskip}
\end{wraptable}
To assess each component, we ablate \method on Qwen3-8B with a 128-token budget on MATH500 and a 1024-token budget on LiveCodeBench.
As shown in Table~\ref{tab:ablation}, query reuse accounts for most of the gain, while query refinement alone provides only marginal gains but becomes far more effective when combined with reuse.
The effects of the two enrichments are therefore synergistic rather than additive.
We conjecture that reuse helps because the recent window alone covers neither the local contexts of earlier reasoning steps nor the global reasoning objective, while refinement strengthens reuse by improving all queries retained in the pool rather than only the current-window query.

\begin{wraptable}{r}{0.4\textwidth}
\centering
\caption{\textbf{Single-KV restriction.}}
\label{tab:penalty}
\footnotesize
\setlength{\tabcolsep}{6pt}
\begin{tabular}{l cc}
\toprule
Method & MATH500 & LCB \\
\midrule
\method (full)     & \textbf{71.6} & \textbf{44.4} \\
~~w/o restriction & 68.6 & 40.5 \\
\bottomrule
\end{tabular}
\vspace{-\baselineskip}
\end{wraptable}
Meanwhile, the single-KV restriction, which retains only each question query's highest-scoring KV pair, is ablated separately in Table~\ref{tab:penalty}: it improves MATH500 by $+3.0$ and LiveCodeBench by $+3.9$ points.
We attribute this gain to the window queries preserving more of the reasoning contexts needed for subsequent decoding, using the budget the restriction frees (Appendix~\ref{app:design-ablations} relaxes the restriction to top-$k$ KV pairs, lowering accuracy).

\subsection{Analysis of Query Enrichment Components}
\label{subsubsec:detailed_anal}
\label{sec:analysis}

To understand the contribution of each query-enrichment component, we analyze them individually under compression.
Specifically, we examine how query refinement improves KV selection, how reusing past-window and question queries preserves important KV pairs beyond the recent context, and how query diversity within the pool $\mathcal{P}$ strengthens reuse by retaining complementary queries.

\vspace{-0.5em}\paragraph{Benefit of query refinement.}

\begin{wrapfigure}{r}{0.4\textwidth}
\centering
\vspace{-\baselineskip}
\includegraphics[width=1.0\linewidth]{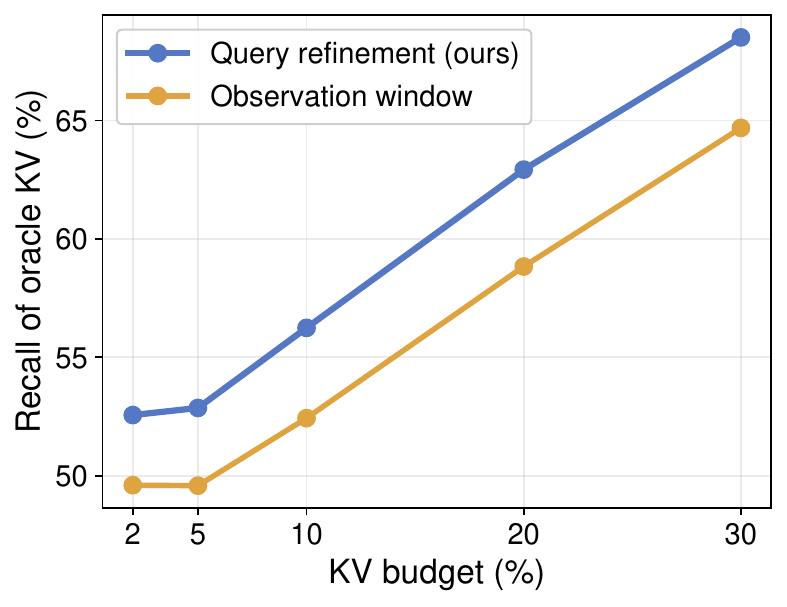}
\caption{\textbf{Query refinement keeps more of the oracle KV at every budget}
(Qasper, Qwen2.5-7B, $n{=}200$).}
\label{fig:qecho}
\vspace{0.5em}
\captionof{table}{\textbf{Effect of query refinement under prefill compression} (\mbox{LongBench} 16-task average, $10\%$ KV budget).}
\label{tab:longbench}
\vspace{0.3em} 
\setlength{\tabcolsep}{3pt}
\resizebox{\linewidth}{!}{%
\begin{tabular}{l ccc}
\toprule
Method & Llama-3.1-8B & Qwen2.5-7B & Qwen3-14B \\
\midrule
No compression  & 45.1 & 48.6 & 50.2 \\
\midrule
SnapKV~\citep{li2024snapkv}             & 43.3 & 42.2 & 48.4 \\
ChunkKV~\citep{chunkkv2024}             & 44.5 & 43.2 & 46.8 \\
\midrule
Vanilla window scoring     & 46.3 & 44.4 & 48.8 \\
+ Query refinement (\textbf{Ours})        & \textbf{46.7} & \textbf{45.4} & \textbf{49.7} \\
\bottomrule
\end{tabular}}
\vspace{-\baselineskip}
\end{wrapfigure}

To investigate the effect of query refinement, we evaluate it under \emph{prefill} compression, where a single compression determines which KV pairs are retained without subsequent query reuse.
Specifically, we measure how well the refined query preserves \emph{oracle KV}, defined as the keys receiving the highest attention during full-cache decoding~\citep{lookaheadqcache2025}.
We report oracle-KV recall as the fraction of oracle KV retained in the compressed cache at each budget (Appendix~\ref{app:recall}).
On Qasper~\citep{dasigi2021qasper}, the refined query consistently achieves higher oracle-KV recall across all budgets than \emph{vanilla window scoring}, which applies Eq.~\ref{eq:baseline-score} with the original observation-window query (Fig.~\ref{fig:qecho}), indicating more effective KV selection.
This improvement also leads to better downstream compression performance.
On the 16 English tasks of LongBench~\citep{bai2024longbench}, spanning long-context QA, summarization, few-shot learning, code, and synthetic tasks, query refinement alone achieves the highest average score among competing compression methods across the evaluated models under a $10\%$ cache budget (Table~\ref{tab:longbench}; per-task results in Appendix~\ref{app:longbench}).
Against vanilla window scoring, which uses the unrefined window query under the same setting, query refinement improves the average score in every model, showing that refinement helps even without query reuse.

\vspace{-0.5em}\paragraph{Benefit of window-query reuse.}
\begin{wrapfigure}{r}{0.5\textwidth}
\centering
\vspace{-\baselineskip}
\includegraphics[width=1.0\linewidth]{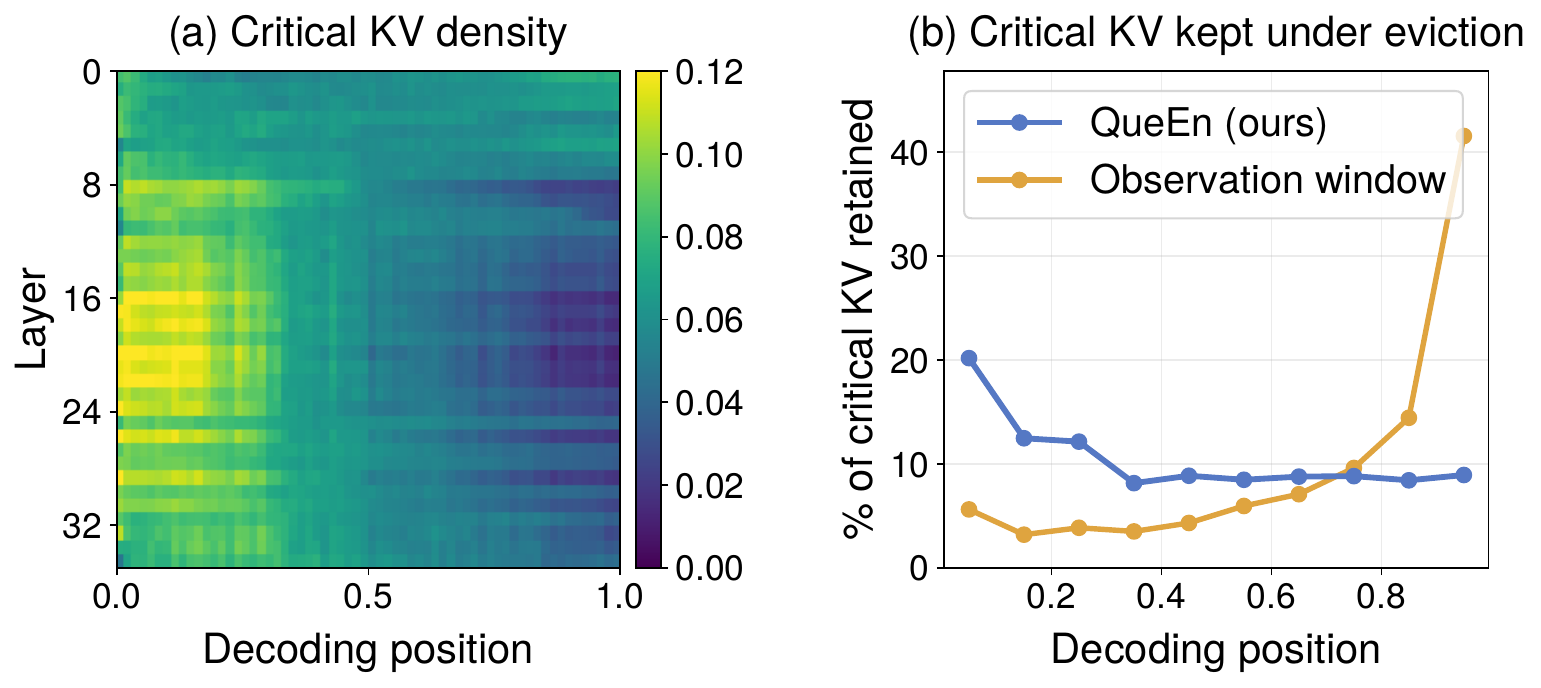}
\caption{\textbf{Critical KV spans every decoding position, and observation-window scoring evicts the distant ones while \method{} retains them} (AIME~2025, Qwen3-8B, budget $512$).}
\label{fig:qpool}
\vspace{-2em}
\end{wrapfigure}

To examine whether retrieval coverage beyond the recent context is needed, we analyze positions of \emph{critical KV} over a reasoning trace of up to 32K tokens (AIME~2025, Qwen3-8B, budget $512$).
Following prior work that regards keys receiving high attention as critical~\citep{zhang2024h2o,scissorhands2023}, we rank each key by the maximum attention it receives from decoding-step queries and define the top $512$ keys as critical KV.
Figure~\ref{fig:qpool}a shows the fraction of KV at each decoding position that is critical; critical KV is spread across positions rather than concentrated at recent positions.
We then examine whether critical KV at all positions is retained after eviction (Fig.~\ref{fig:qpool}b).
Observation-window scoring relies only on queries from the recent context, so it retains critical KV mostly at recent positions, whereas \method, reusing past-window queries that represent earlier reasoning states, retains critical KV across positions, and the same pattern appears in every layer and KV head (see Appendix~\ref{app:reuse-heatmap}).
Retaining critical KV beyond recent positions improves compression performance: \method{} reaches $35.8\%$ accuracy while observation-window scoring drops to $1.2\%$, indicating the importance of the coverage that query reuse provides.

\begin{figure}[t]
\centering
\includegraphics[width=1.0\textwidth]{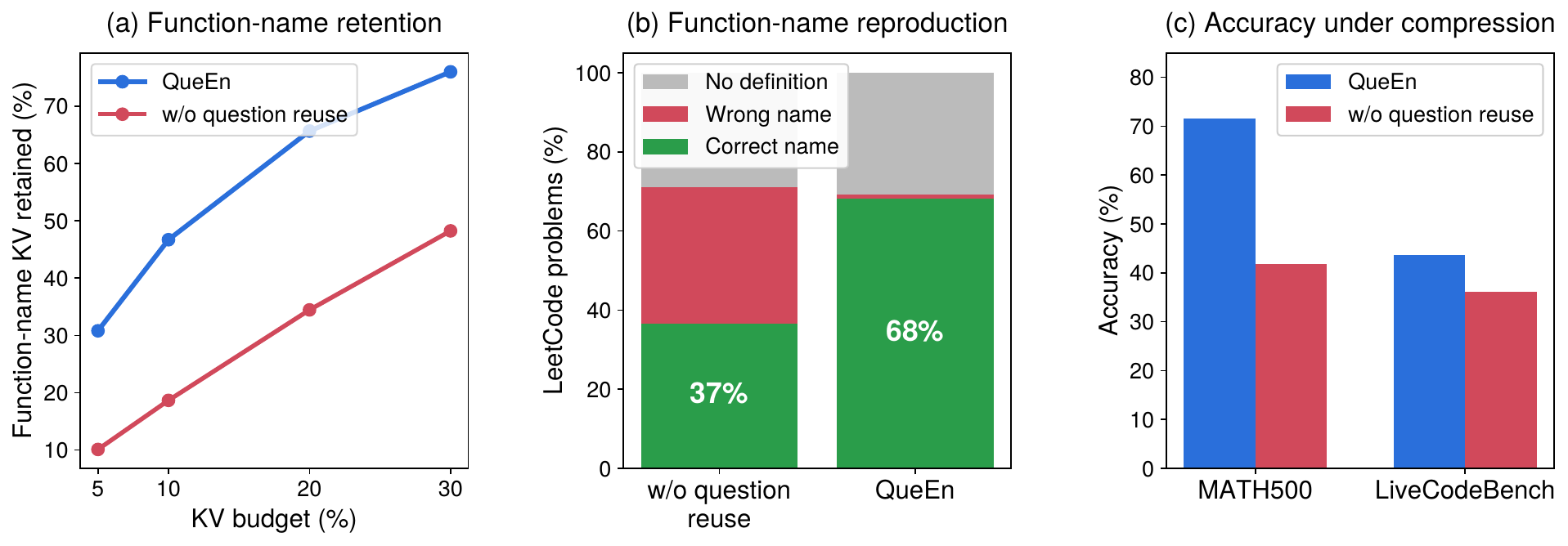}
\vspace{-1.5em}
\caption{\textbf{Question-query reuse retains the function name the answer must reproduce, which window queries alone evict} (LiveCodeBench LeetCode, Qwen3-8B).
\textbf{(a)} Without the question query the name is barely retained across budgets;
\textbf{(b)} reuse reproduces the correct name where window queries alone hallucinate;
\textbf{(c)} and it improves accuracy on MATH500 and LiveCodeBench.}
\label{fig:qrecall}
\vspace{-1em}
\end{figure}

\vspace{-0.5em}\paragraph{Benefit of question-query reuse.}
To investigate the benefit of question-query reuse, we examine whether it preserves KV pairs tied to the overall reasoning objective.
As decoding proceeds, the recent window increasingly reflects local reasoning steps, so scoring guided by it alone can evict objective-relevant KV pairs still needed for the correct answer.
Question-query reuse addresses this by anchoring the retrieval to the reasoning objective.
To verify this, we analyze LiveCodeBench LeetCode tasks, where the function name specified in the problem must be reproduced exactly in the generated answer.
Its retention in the cache thus directly measures whether objective-relevant context is preserved.
With question-query reuse, \method retains more of these \emph{function-name tokens} across all budgets (Fig.~\ref{fig:qrecall}a), and correct function-name reproduction increases from $37\%$ to $68\%$ (Fig.~\ref{fig:qrecall}b).
Beyond this case, adding the question query improves accuracy under compression on MATH500 and LiveCodeBench (Fig.~\ref{fig:qrecall}c), showing that retaining objective-relevant KV pairs leads to more accurate generation.
Appendix~\ref{app:qual-name} presents a qualitative example of the hallucinated function name.

\vspace{-0.5em}\paragraph{Benefit of window-query diversity.}
\begin{wrapfigure}{r}{0.3\textwidth}
\centering
\vspace{-\baselineskip}
\includegraphics[width=\linewidth]{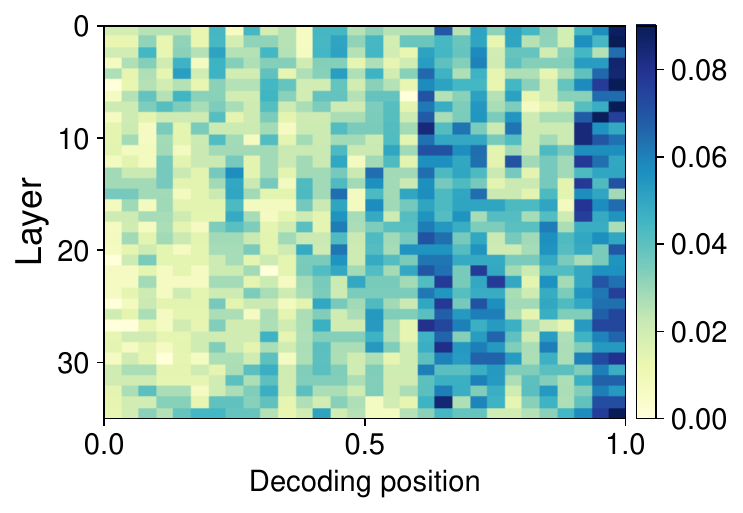}
\caption{\textbf{Positions from which the pooled window queries were extracted}, at the last compression cycle.}
\label{fig:qpool-diversity}
\vspace{-\baselineskip}
\end{wrapfigure}

To examine whether diversity selection (Eq.~\ref{eq:redundancy}) contributes to the accuracy gain, we replace it with a first-in-first-out (FIFO) pool of the same size ($S{=}8$), which retains only the most recent window queries.
Figure~\ref{fig:qpool-diversity} visualizes where the window queries pooled by diversity selection were extracted at the last compression cycle (Qwen3-8B, AIME~2025, $B{=}2048$, 32K-token generation limit), with darker cells indicating more queries from a given decoding position.
Diversity selection draws window queries throughout the decoded sequence and retains different queries at each layer.
Replacing diversity selection with FIFO reduces accuracy by $7.1$ points (54.2$\rightarrow$47.1), showing that query diversity broadens retrieval coverage and improves compression performance (same trend on the other benchmarks; Appendix~\ref{app:design-ablations}).


\subsection{Efficiency and Hyperparameter Sensitivity}
\label{sec:eff-robust}

We evaluate the efficiency and robustness of \method beyond task accuracy. 
We examine runtime efficiency, decoding-length inflation under compression, and sensitivity to key hyperparameters.

\vspace{-0.5em}
\paragraph{Runtime efficiency.}

\begin{wraptable}{r}{0.5\textwidth}
\centering
\vspace{-\baselineskip}
\caption{\textbf{Efficiency comparison.} $\dagger$: without batch-scalable reuse scheduling (Sec.~\ref{subsubsec:cross_reuse}).}
\label{tab:eff}
\footnotesize
\setlength{\tabcolsep}{4pt}
\resizebox{\linewidth}{!}{%
\begin{tabular}{lcccc}
\toprule
Measure & Full-KV & TriAttn. & \method$^\dagger$ & \method \\
\midrule
Max batch  & 13  & 21    & 10    & \textbf{46} \\
Throughput (tok/s) & 122 & 234.9 & 178.4 & \textbf{523.7} \\
\bottomrule
\end{tabular}}
\vspace{-\baselineskip}
\end{wraptable}
We compare the maximum servable batch size and throughput of Full-KV, TriAttention, and \method on Qwen3-8B under a decoding-heavy workload with a 256-token input, a 16{,}384-token decode, and budget $B{=}3072$ (Table~\ref{tab:eff}).
Compression increases the maximum batch size from $13$ for Full-KV to $21$ for TriAttention and $46$ for \method.
Although TriAttention and \method use the same cache budget, \method supports a $2.2\times$ larger batch because our proposed \emph{batch-scalable reuse scheduling} reduces peak memory during compression.
Without it (\method$^\dagger$), the query pool $\mathcal{P}$ and the full query-by-key attention matrix must reside on the GPU, which lowers the maximum batch to $10$ and the throughput to $178.4$ tok/s.
At its maximum batch size, \method achieves $4.3\times$ the throughput of Full-KV and $2.2\times$ that of TriAttention (a comparison at the same batch size is given in Appendix~\ref{app:iso-batch}).

\begin{figure}[t]
\centering
\includegraphics[width=1.0\textwidth]{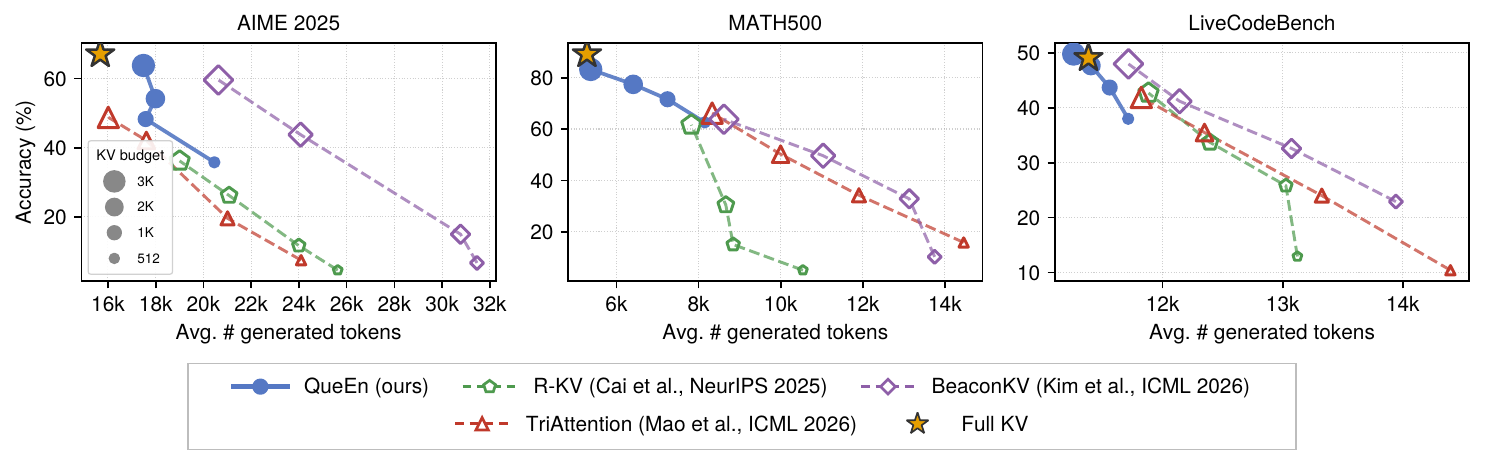}
\vspace{-2em}
\caption{\textbf{Decoding-length inflation under compression.}
Accuracy \vs average \# of generated tokens across cache budgets on AIME~2025, MATH500, and LiveCodeBench (Qwen3-8B).}
\label{fig:length-inflation-acc}
\vspace{-1em}
\end{figure}

\begin{wrapfigure}{r}{0.35\textwidth}
\centering
\vspace{-0.5em}
\includegraphics[width=1.0\linewidth]{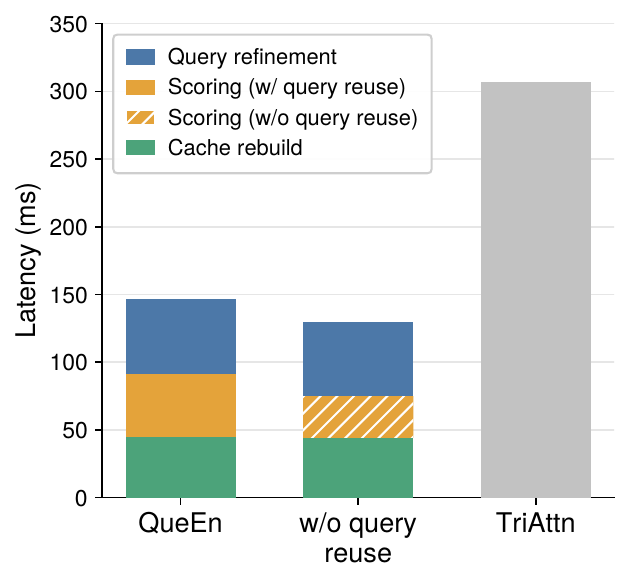}
\vspace{-2.5em}
\captionof{figure}{\textbf{Latency breakdown.}}
\label{fig:percomp}
\vspace{-1em}
\end{wrapfigure}
We then compare compression latency with TriAttention (Fig.~\ref{fig:percomp}), where \method remains faster despite query refinement and reuse.
Both enrichments add modest overhead because they are implemented as parallel matrix operations that utilize the GPU efficiently.
Specifically, refinement processes the $E$ tokens of the window in parallel, while query reuse adds rows to the same attention-scoring matrix multiplication in Eq.~\ref{eq:baseline-score}.
Compared to \method{} without query reuse, query fetching and tiled scoring increase per-compression latency by about $13\%$, while about a third of that latency is cache rebuilding, which enrichment does not affect (Appendix~\ref{app:reuse-latency}).
Because compression occurs only once every $256$ decoding steps, the added overhead has little impact on overall throughput.

\vspace{-0.5em}\paragraph{Decoding-length inflation under compression.}
Aggressive compression can lengthen the reasoning chain as the model tends to overthink~\citep{skipkv2026}.
To examine this phenomenon, we measure both the average number of generated tokens and accuracy across cache budgets on all three benchmarks (Fig.~\ref{fig:length-inflation-acc}).
\method shows little decoding-length inflation while maintaining accuracy, whereas other methods generate substantially longer outputs and suffer larger accuracy drops under tight budgets.
We conjecture that \method helps preserve KV needed for reasoning, reducing the need to reconstruct lost intermediate information and thereby mitigating decoding-length inflation.

\vspace{-0.5em}
\paragraph{Hyperparameter sensitivity.}
\begin{wraptable}{r}{0.42\textwidth}
\centering
\vspace{-\baselineskip}
\caption{\textbf{Hyperparameter sensitivity.} \\Default settings are in \textbf{bold}.}
\label{tab:hparam}
\scriptsize
\setlength{\tabcolsep}{3pt}
\renewcommand{\arraystretch}{0.98}
\begin{tabular}{@{}lcccc@{}}
\toprule
\textit{Window length} $E$
    & 16 & \textbf{32} & 64 & 128 \\
LongBench avg. (\%)
    & 49.00 & \textbf{49.72} & 49.47 & 49.29 \\
\midrule
\textit{Pool size} $S$
    & 2 & 4 & \textbf{8} & 16 \\
MATH500 (\%)
    & 78.0 & 82.0 & \textbf{83.2} & 83.6 \\
\bottomrule
\end{tabular}
\vspace{-\baselineskip}
\end{wraptable}
We study the sensitivity to refinement window length $E$ and pool size $S$, the number of window queries the pool holds (Table~\ref{tab:hparam}). 
On LongBench, accuracy is stable across $E$ and peaks at $E{=}32$ (Qwen3-14B, $10\%$ cache budget). 
On MATH500, accuracy plateaus beyond $S{=}8$ (Qwen3-8B, budget $B{=}512$).
We therefore adopt these as defaults for all models and benchmarks, without any task-specific tuning.


\section{Conclusion}
\label{sec:conclusion}

We viewed KV cache eviction as a retrieval problem over the cached KV and identified two limitations of the query that guides it: restricted query encoding under causal masking and a retrieval biased toward recent context.
\method addresses both through \emph{query enrichment}, scoring the cache with refined and reused queries instead of the raw window queries.
\emph{Intra-window refinement} encodes the window again once it is complete so that each query reflects the whole window, and \emph{cross-context reuse} maintains a diverse pool of past-window queries together with the question query, covering earlier reasoning steps and the global reasoning objective.
To make query reuse practical, we propose \emph{batch-scalable reuse scheduling}, which lets \method serve larger batches.
On three long-reasoning benchmarks, \method consistently outperforms existing methods.
In particular, on LiveCodeBench, it matches uncompressed accuracy at $5.2\times$ less KV memory and $4.1\times$ higher throughput.
Our analysis attributes these gains to the enriched queries, which retain critical KV across all decoding positions and the KV pairs carrying the reasoning objective, both of which observation-window scoring evicts.

\section*{AI Use Statement}

In accordance with the ICLR 2027 policy, we declare that generative AI tools were not employed for any task subject to mandatory disclosure.
Their use was confined to language editing, specifically the correction of linguistic errors and the refinement of clarity in text drafted by the authors.
Each modification proposed by these tools was carefully examined by the authors to verify that the technical content and claims were preserved.
The authors are solely responsible for the content of this manuscript, including any material prepared with AI assistance.

\section*{Reproducibility Statement}

We have made several efforts to ensure the reproducibility of our results. 
Sec.~\ref{sec:method:pool} describes each component of \method, and Appendix~\ref{app:algorithm} provides the full procedure (Algorithm~\ref{app:algorithm-cycle}) along with implementation notes. 
All hyperparameters ($E{=}32$, $S{=}8$, and a tile size of 64) are fixed across every model and benchmark (Sec.~\ref{sec:setup}). 
Appendix~\ref{app:expdetails} details the datasets, the generation and evaluation protocol, the baseline configurations, and the hardware and software environment. 
All models and benchmarks we use are publicly available, and all baselines are run from their official implementations. 
We will release code publicly upon publication.

\bibliography{iclr2027_conference}

@inproceedings{lewis2020rag,
  title={Retrieval-augmented generation for knowledge-intensive {NLP} tasks},
  author={Lewis, Patrick and Perez, Ethan and Piktus, Aleksandra and Petroni, Fabio and Karpukhin, Vladimir and Goyal, Naman and K{\"u}ttler, Heinrich and Lewis, Mike and Yih, Wen-tau and Rockt{\"a}schel, Tim and others},
  booktitle={Advances in Neural Information Processing Systems (NeurIPS)},
  year={2020}
}

@inproceedings{yang2018hotpotqa,
  title={{HotpotQA}: A dataset for diverse, explainable multi-hop question answering},
  author={Yang, Zhilin and Qi, Peng and Zhang, Saizheng and Bengio, Yoshua and Cohen, William W. and Salakhutdinov, Ruslan and Manning, Christopher D.},
  booktitle={Empirical Methods in Natural Language Processing (EMNLP)},
  year={2018}
}

@inproceedings{wei2022cot,
  title={Chain-of-thought prompting elicits reasoning in large language models},
  author={Wei, Jason and Wang, Xuezhi and Schuurmans, Dale and Bosma, Maarten and Ichter, Brian and Xia, Fei and Chi, Ed H. and Le, Quoc V. and Zhou, Denny},
  booktitle={Advances in Neural Information Processing Systems (NeurIPS)},
  year={2022}
}

@article{deepseek2025r1,
  title={{DeepSeek-R1} incentivizes reasoning in {LLMs} through reinforcement learning},
  author={Guo, Daya and Yang, Dejian and Zhang, Haowei and Song, Junxiao and Wang, Peiyi and Zhu, Qihao and Xu, Runxin and Zhang, Ruoyu and Ma, Shirong and Bi, Xiao and others},
  journal={Nature},
  volume={645},
  pages={633--638},
  year={2025},
  doi={10.1038/s41586-025-09422-z}
}

@inproceedings{kwon2023vllm,
  title={Efficient memory management for large language model serving with {PagedAttention}},
  author={Kwon, Woosuk and Li, Zhuohan and Zhuang, Siyuan and Sheng, Ying and Zheng, Lianmin and Yu, Cody Hao and Gonzalez, Joseph E. and Zhang, Hao and Stoica, Ion},
  booktitle={Symposium on Operating Systems Principles (SOSP)},
  year={2023}
}

@inproceedings{zhang2024h2o,
  title={{H2O}: Heavy-hitter oracle for efficient generative inference of large language models},
  author={Zhang, Zhenyu and Sheng, Ying and Zhou, Tianyi and Chen, Tianlong and Zheng, Lianmin and Cai, Ruisi and Song, Zhao and Tian, Yuandong and R{\'e}, Christopher and Barrett, Clark and others},
  booktitle={Advances in Neural Information Processing Systems (NeurIPS)},
  year={2023}
}

@inproceedings{li2024snapkv,
  title={{SnapKV}: {LLM} knows what you are looking for before generation},
  author={Li, Yuhong and Huang, Yingbing and Yang, Bowen and Venkitesh, Bharat and Locatelli, Acyr and Ye, Hanchen and Cai, Tianle and Lewis, Patrick and Chen, Deming},
  booktitle={Advances in Neural Information Processing Systems (NeurIPS)},
  year={2024}
}

@inproceedings{pyramidkv2024,
  title={{PyramidKV}: Dynamic {KV} cache compression based on pyramidal information funneling},
  author={Cai, Zefan and Zhang, Yichi and Gao, Bofei and Liu, Yuliang and Li, Yucheng and Liu, Tianyu and Lu, Keming and Xiong, Wayne and Dong, Yue and Hu, Junjie and Xiao, Wen},
  booktitle={Conference on Language Modeling (COLM)},
  year={2025}
}

@inproceedings{chunkkv2024,
  title={{ChunkKV}: Semantic-preserving {KV} cache compression for efficient long-context {LLM} inference},
  author={Liu, Xiang and Tang, Zhenheng and Dong, Peijie and Li, Zeyu and Liu, Yue and Li, Bo and Hu, Xuming and Chu, Xiaowen},
  booktitle={Advances in Neural Information Processing Systems (NeurIPS)},
  year={2025}
}

@inproceedings{adakv2025,
  title={{Ada-KV}: Optimizing {KV} cache eviction by adaptive budget allocation for efficient {LLM} inference},
  author={Feng, Yuan and Lv, Junlin and Cao, Yukun and Xie, Xike and Zhou, S. Kevin},
  booktitle={Advances in Neural Information Processing Systems (NeurIPS)},
  year={2025}
}

@inproceedings{flashattention,
  title={{FlashAttention}: Fast and Memory-Efficient Exact Attention with {IO}-Awareness},
  author={Dao, Tri and Fu, Daniel Y. and Ermon, Stefano and Rudra, Atri and R{\'e}, Christopher},
  booktitle={Advances in Neural Information Processing Systems (NeurIPS)},
  year={2022}
}

@inproceedings{rkv2024,
  title={{R-KV}: Redundancy-aware {KV} cache compression for reasoning models},
  author={Cai, Zefan and Xiao, Wen and Sun, Hanshi and Luo, Cheng and Zhang, Yikai and Wan, Ke and Li, Yucheng and Zhou, Yeyang and Chang, Li-Wen and Gu, Jiuxiang and Dong, Zhen and Anandkumar, Anima and Asi, Abedelkadir and Hu, Junjie},
  booktitle={Advances in Neural Information Processing Systems (NeurIPS)},
  year={2025}
}

@inproceedings{infinigen2024,
  title={{InfiniGen}: Efficient Generative Inference of Large Language Models with Dynamic {KV} Cache Management},
  author={Lee, Wonbeom and Lee, Jungi and Seo, Junghwan and Sim, Jaewoong},
  booktitle={18th USENIX Symposium on Operating Systems Design and Implementation (OSDI 24)},
  pages={155--172},
  publisher={USENIX Association},
  year={2024},
  note={arXiv:2406.19707}
}

@inproceedings{kvzip2025,
  title={{KVzip}: Query-agnostic {KV} cache compression with context reconstruction},
  author={Kim, Jang-Hyun and Kim, Jinuk and Kwon, Sangwoo and Lee, Jae W. and Yun, Sangdoo and Song, Hyun Oh},
  booktitle={Advances in Neural Information Processing Systems (NeurIPS)},
  year={2025}
}

@inproceedings{springer2024echo,
  title={Repetition improves language model embeddings},
  author={Springer, Jacob Mitchell and Kotha, Suhas and Fried, Daniel and Neubig, Graham and Raghunathan, Aditi},
  booktitle={International Conference on Learning Representations (ICLR)},
  year={2025}
}

@inproceedings{xu2024rereading,
  title={Re-reading improves reasoning in large language models},
  author={Xu, Xiaohan and Tao, Chongyang and Shen, Tao and Xu, Can and Xu, Hongbo and Long, Guodong and Lou, Jian-Guang and Ma, Shuai},
  booktitle={Empirical Methods in Natural Language Processing (EMNLP)},
  year={2024}
}

@inproceedings{zhang2025lazyeviction,
  title={{LazyEviction}: Lagged {KV} Eviction with Attention Pattern Observation for Efficient Long Reasoning},
  author={Zhang, Haoyue and Zhang, Hualei and Ma, Xiaosong and Zhang, Jie and Guo, Song},
  booktitle={Proceedings of the 64th Annual Meeting of the Association for Computational Linguistics (Volume 1: Long Papers)},
  publisher={Association for Computational Linguistics},
  pages={36335--36352},
  doi={10.18653/v1/2026.acl-long.1683},
  year={2026},
  note={arXiv:2506.15969}
}

@inproceedings{bai2024longbench,
  title={{LongBench}: A bilingual, multitask benchmark for long context understanding},
  author={Bai, Yushi and Lv, Xin and Zhang, Jiajie and Lyu, Hongchang and Tang, Jiankai and Huang, Zhidian and Du, Zhengxiao and Liu, Xiao and Zeng, Aohan and Hou, Lei and others},
  booktitle={Proceedings of the 62nd Annual Meeting of the Association for Computational Linguistics (Volume 1: Long Papers)},
  publisher={Association for Computational Linguistics},
  pages={3119--3137},
  doi={10.18653/v1/2024.acl-long.172},
  year={2024}
}

@inproceedings{jain2025livecodebench,
  title={{LiveCodeBench}: Holistic and contamination free evaluation of large language models for code},
  author={Jain, Naman and Han, King and Gu, Alex and Li, Wen-Ding and Yan, Fanjia and Zhang, Tianjun and Wang, Sida I. and Solar-Lezama, Armando and Sen, Koushik and Stoica, Ion},
  booktitle={International Conference on Learning Representations (ICLR)},
  year={2025}
}

@article{qwen3,
  title={{Qwen3} technical report},
  author={Yang, An and Li, Anfeng and Yang, Baosong and Zhang, Beichen and Hui, Binyuan and Zheng, Bo and Yu, Bowen and Gao, Chang and Huang, Chengen and Lv, Chenxu and others},
  journal={arXiv preprint arXiv:2505.09388},
  year={2025}
}

@inproceedings{dasigi2021qasper,
  title     = {A Dataset of Information-Seeking Questions and Answers Anchored in Research Papers},
  author    = {Dasigi, Pradeep and Lo, Kyle and Beltagy, Iz and Cohan, Arman and Smith, Noah A. and Gardner, Matt},
  booktitle = {Proceedings of the 2021 Conference of the North American Chapter of the Association for Computational Linguistics: Human Language Technologies (NAACL-HLT)},
  pages     = {4599--4610},
  year      = {2021},
  publisher = {Association for Computational Linguistics}
}

@inproceedings{keydiff2025,
  title={{KeyDiff}: Key Similarity-Based {KV} Cache Eviction for Long-Context {LLM} Inference in Resource-Constrained Environments},
  author={Park, Junyoung and Jones, Dalton and Morse, Matthew J. and Goel, Raghavv and Lee, Mingu and Lott, Chris},
  booktitle={Advances in Neural Information Processing Systems (NeurIPS)},
  year={2025}
}

@inproceedings{vatp2024,
  title={Attention Score is not All You Need for Token Importance Indicator in {KV} Cache Reduction: Value Also Matters},
  author={Guo, Zhiyu and Kamigaito, Hidetaka and Watanabe, Taro},
  booktitle={Proceedings of the 2024 Conference on Empirical Methods in Natural Language Processing (EMNLP)},
  year={2024}
}

@inproceedings{dynts2026,
  title={Dynamic Thinking-Token Selection for Efficient Reasoning in Large Reasoning Models},
  author={Guo, Zhenyuan and Chen, Tong and Meng, Wenlong and Gong, Chen and Yu, Xin and Wei, Chengkun and Chen, Wenzhi},
  booktitle={Proceedings of the 43rd International Conference on Machine Learning (ICML)},
  year={2026}
}

@inproceedings{triattention2026,
  title={{TriAttention}: Efficient Long Reasoning with Trigonometric {KV} Compression},
  author={Mao, Weian and Lin, Xi and Huang, Wei and Xie, Yuxin and Fu, Tianfu and Zhuang, Bohan and Han, Song and Chen, Yukang},
  booktitle={Proceedings of the 43rd International Conference on Machine Learning (ICML)},
  year={2026}
}

@inproceedings{rpc2025,
  title={Reasoning Path Compression: Compressing Generation Trajectories for Efficient {LLM} Reasoning},
  author={Song, Jiwon and Jo, Dongwon and Kim, Yulhwa and Kim, Jae-Joon},
  booktitle={Advances in Neural Information Processing Systems (NeurIPS)},
  year={2025}
}

@inproceedings{lightman2023letsverify,
  title={Let's Verify Step by Step},
  author={Lightman, Hunter and Kosaraju, Vineet and Burda, Yura and Edwards, Harri and Baker, Bowen and Lee, Teddy and Leike, Jan and Schulman, John and Sutskever, Ilya and Cobbe, Karl},
  booktitle={International Conference on Learning Representations (ICLR)},
  year={2024}
}

@misc{aime2025,
  author={{MAA}},
  title={{AIME} 2025 Problems ({AIME} 2025-{I} and 2025-{II})},
  howpublished={\url{https://artofproblemsolving.com/wiki/index.php/2025_AIME_I_Problems}, \url{https://artofproblemsolving.com/wiki/index.php/2025_AIME_II_Problems}},
  year={2025},
  note={Accessed: 2026-07-21}
}

@inproceedings{skipkv2026,
  title={{SkipKV}: Selective Skipping of {KV} Generation and Storage for Efficient Inference with Large Reasoning Models},
  author={Tian, Jiayi and Azizi, Seyedarmin and Zhao, Yequan and Baghaei Potraghloo, Erfan and McPherson, Sean and Sridhar, Sharath Nittur and Wang, Zhengyang and Zhang, Zheng and Pedram, Massoud and Kundu, Souvik},
  booktitle={Proceedings of the 9th Conference on Machine Learning and Systems (MLSys)},
  year={2026}
}

@inproceedings{scissorhands2023,
  title={Scissorhands: Exploiting the Persistence of Importance Hypothesis for {LLM} {KV} Cache Compression at Test Time},
  author={Liu, Zichang and Desai, Aditya and Liao, Fangshuo and Wang, Weitao and Xie, Victor and Xu, Zhaozhuo and Kyrillidis, Anastasios and Shrivastava, Anshumali},
  booktitle={NeurIPS}, year={2023}, note={arXiv:2305.17118}
}

@inproceedings{lookaheadqcache2025,
  title={{Lookahead Q-Cache}: Achieving More Consistent {KV} Cache Eviction via Pseudo Query},
  author={Wang, Yixuan and Ji, Shiyu and Liu, Yijun and Xu, Yuzhuang and Xu, Yang and Zhu, Qingfu and Che, Wanxiang},
  booktitle={EMNLP}, year={2025}, note={arXiv:2505.20334}
}

@inproceedings{arkvale2024,
  title     = {{ArkVale}: Efficient Generative {LLM} Inference with Recallable Key-Value Eviction},
  author    = {Chen, Renze and Wang, Zhuofeng and Cao, Beiquan and Wu, Tong and Zheng, Size and Li, Xiuhong and Wei, Xuechao and Yan, Shengen and Li, Meng and Liang, Yun},
  booktitle = {Advances in Neural Information Processing Systems (NeurIPS)},
  year      = {2024}
}

@inproceedings{retrievalattention2025,
  title     = {{RetrievalAttention}: Accelerating Long-Context {LLM} Inference via Vector Retrieval},
  author    = {Liu, Di and Chen, Meng and Lu, Baotong and Jiang, Huiqiang and Han, Zhenhua and Zhang, Qianxi and Chen, Qi and Zhang, Chengruidong and Ding, Bailu and Zhang, Kai and Chen, Chen and Yang, Fan and Yang, Yuqing and Qiu, Lili},
  booktitle = {Advances in Neural Information Processing Systems (NeurIPS)},
  year      = {2025}
}

@inproceedings{llm2vec2024,
  title     = {{LLM2Vec}: Large Language Models Are Secretly Powerful Text Encoders},
  author    = {BehnamGhader, Parishad and Adlakha, Vaibhav and Mosbach, Marius and Bahdanau, Dzmitry and Chapados, Nicolas and Reddy, Siva},
  booktitle = {Conference on Language Modeling (COLM)},
  year      = {2024}
}

@inproceedings{nvembed2025,
  title     = {{NV-Embed}: Improved Techniques for Training {LLMs} as Generalist Embedding Models},
  author    = {Lee, Chankyu and Roy, Rajarshi and Xu, Mengyao and Raiman, Jonathan and Shoeybi, Mohammad and Catanzaro, Bryan and Ping, Wei},
  booktitle = {International Conference on Learning Representations (ICLR)},
  year      = {2025}
}

@inproceedings{hendrycks2021math,
  title     = {Measuring Mathematical Problem Solving With the {MATH} Dataset},
  author    = {Hendrycks, Dan and Burns, Collin and Kadavath, Saurav and Arora, Akul and Basart, Steven and Tang, Eric and Song, Dawn and Steinhardt, Jacob},
  booktitle = {NeurIPS Datasets and Benchmarks Track},
  year      = {2021}
}

@inproceedings{beaconkv2026,
  title={{BeaconKV}: Key-Value Cache Compression Guided by Beacon Queries for Efficient Large Reasoning Model Inference},
  author={Kim, Janghyeon and Kim, Minsoo and Shim, Kyuhong and Choi, Jungwook},
  booktitle={Proceedings of the 43rd International Conference on Machine Learning (ICML)},
  series={Proceedings of Machine Learning Research},
  volume={306},
  year={2026},
  publisher={PMLR}
}

@inproceedings{lookaheadkv2026,
  title={{LookaheadKV}: Fast and Accurate {KV} Cache Eviction by Glimpsing into the Future without Generation},
  author={Ahn, Jinwoo and Seong, Ingyu and Kedia, Akhil and Kim, Junhan and Jang, Hyemi and Lee, Kangwook and Jeon, Yongkweon},
  booktitle={International Conference on Learning Representations (ICLR)},
  year={2026}
}

@article{su2024roformer,
  title={{RoFormer}: Enhanced transformer with {Rotary Position Embedding}},
  author={Su, Jianlin and Ahmed, Murtadha and Lu, Yu and Pan, Shengfeng and Bo, Wen and Liu, Yunfeng},
  journal={Neurocomputing},
  volume={568},
  pages={127063},
  year={2024}
}

@inproceedings{causal2vec2026,
  title     = {{Causal2Vec}: Improving Decoder-only {LLMs} as Embedding Models through a Contextual Token},
  author    = {Lin, Ailiang and Li, Zhuoyun and Wang, Yusong and Funakoshi, Kotaro and Okumura, Manabu},
  booktitle = {Proceedings of the 64th Annual Meeting of the Association for Computational Linguistics (Volume 1: Long Papers)},
  publisher = {Association for Computational Linguistics},
  pages     = {22769--22788},
  doi       = {10.18653/v1/2026.acl-long.1042},
  year      = {2026}
}

@inproceedings{pope2023scaling,
  title     = {Efficiently Scaling Transformer Inference},
  author    = {Pope, Reiner and Douglas, Sholto and Chowdhery, Aakanksha and Devlin, Jacob and Bradbury, James and Levskaya, Anselm and Heek, Jonathan and Xiao, Kefan and Agrawal, Shivani and Dean, Jeff},
  booktitle = {Proceedings of Machine Learning and Systems (MLSys)},
  volume    = {5},
  year      = {2023}
}

@inproceedings{shadowkv2025,
  title={{ShadowKV}: {KV} Cache in Shadows for High-Throughput Long-Context {LLM} Inference},
  author={Sun, Hanshi and Chang, Li-Wen and Bao, Wenlei and Zheng, Size and Zheng, Ningxin and Liu, Xin and Dong, Harry and Chi, Yuejie and Chen, Beidi},
  booktitle={International Conference on Machine Learning (ICML)},
  year={2025}
}

@inproceedings{flashattention2,
  title={{FlashAttention-2}: Faster Attention with Better Parallelism and Work Partitioning},
  author={Dao, Tri},
  booktitle={International Conference on Learning Representations (ICLR)},
  year={2024}
}

@inproceedings{wolf2020transformers,
  title={Transformers: State-of-the-Art Natural Language Processing},
  author={Wolf, Thomas and Debut, Lysandre and Sanh, Victor and Chaumond, Julien and Delangue, Clement and Moi, Anthony and Cistac, Pierric and Rault, Tim and Louf, R{\'e}mi and Funtowicz, Morgan and Davison, Joe and Shleifer, Sam and von Platen, Patrick and Ma, Clara and Jernite, Yacine and Plu, Julien and Xu, Canwen and Le Scao, Teven and Gugger, Sylvain and Drame, Mariama and Lhoest, Quentin and Rush, Alexander M.},
  booktitle={Conference on Empirical Methods in Natural Language Processing (EMNLP): System Demonstrations},
  year={2020}
}

@inproceedings{foresightkv2026,
  title={{ForesightKV}: Optimizing {KV} Cache Eviction for Reasoning Models by Learning Long-Term Contribution},
  author={Dong, Zican and Liu, Peiyu and Li, Junyi and Chen, Zhipeng and Peng, Han and Wang, Shuo and Zhao, Wayne Xin},
  booktitle={Proceedings of the 43rd International Conference on Machine Learning (ICML)},
  year={2026}
}
\bibliographystyle{iclr2027_conference}
\clearpage

\appendix
\raggedbottom

\startcontents[appendix]
\section*{Appendix Contents}
\printcontents[appendix]{l}{1}{\setcounter{tocdepth}{2}}
\vspace{1em}

\section{Algorithm and Implementation Details}
\label{app:algorithm}

\subsection{Algorithm}
\label{app:algorithm-cycle}

Algorithm~\ref{alg:compression-cycle} gives the procedure of one decoding-time
compression cycle at layer $\ell$, mirroring the implementation.

\begin{algorithm}[t]
\caption{\method{} scoring at one compression cycle (per layer $\ell$)}
\label{alg:compression-cycle}
\begin{algorithmic}[1]
\Require Transformer $f_{\mathrm{LM}}$; cache $\mathcal{C}$; observation window $W$ ($|W|{=}E$); question tokens $\mathcal{Q}$; budget $B$
\Require persistent state: pool $\mathcal{P}_{\ell,h}$ for each head $h$ (at most $S$ window queries, the same across heads, and the question query)
\If{first compression cycle}
  \State $\mathrm{input} \gets [\,\mathcal{Q} \,\|\, W\,]$ \Comment{question tokens prepended to the repeated window}
\Else
  \State $\mathrm{input} \gets W$
\EndIf
\State Forward the input through $f_{\mathrm{LM}}$ with $\mathcal{C}$ \Comment{$\mathcal{C}$ is left unchanged}
\State $\tilde{q}^{W}_\ell \gets$ Refined queries of the current window $W$ in the $\ell$-th attention layer
\If{first compression cycle}
  \State $\tilde{q}^{Q}_\ell \gets$ Refined queries of the question tokens $\mathcal{Q}$ in the $\ell$-th attention layer
  \State add $\tilde{q}^{Q}_\ell$ to $\mathcal{P}_{\ell,h}$ \Comment{kept for all later cycles; exempt from diversity selection}
\EndIf
\State append $\tilde{q}^{W}_\ell$ to $\mathcal{P}_{\ell,h}$
\If{$\mathcal{P}_{\ell,h}$ holds more than $S$ window queries}
  \State remove the window query with the largest redundancy $r(j)$ \Comment{diversity selection (Eq.~\ref{eq:redundancy})}
\EndIf
\State apply RoPE to each query in $\mathcal{P}_{\ell,h}$ at positions starting from the current sequence length
\State restrict each question query's row of $A_{\ell,h}$ to its highest-scoring key \Comment{single-KV restriction}
\State score the cached keys by Eq.~\ref{eq:baseline-score}, using the queries in $\mathcal{P}_{\ell,h}$
\State sort all keys by score across heads and layers; remove the lowest-scoring ones to meet budget $B$
\end{algorithmic}
\end{algorithm}

\subsection{Implementation notes}
\label{app:impl}

We note three implementation details.
(i) The pool holds queries from earlier cycles as well as the current one, so we apply RoPE~\citep{su2024roformer} at the current sequence length, letting every query attend to the whole cache, including tokens formed after it.
(ii) The redundancy in Eq.~\ref{eq:redundancy} is computed from the window query vectors alone, averaging each query over the $E$ tokens of the window and then averaging the cosine similarity over heads.
(iii) The question query is refined only at the first compression cycle, and the same vectors are reused at every later cycle.

\section{Experimental Details}
\label{app:expdetails}

\subsection{Datasets}

\paragraph{AIME 2025.} All $30$ problems of the 2025 American Invitational Mathematics Examination~\citep{aime2025} (AIME 2025-I and 2025-II, $15$ problems each).
Every answer is an integer in $[0, 999]$, and we report exact-match accuracy on the final answer.

\paragraph{MATH500.} The $500$-problem subset of the MATH dataset~\citep{hendrycks2021math} curated by \citet{lightman2023letsverify}.
We take the answer from the last \texttt{\textbackslash boxed\{\}} and grade it by symbolic equivalence to the reference answer, up to LaTeX formatting.

\paragraph{LiveCodeBench.} $279$ problems from LiveCodeBench~\citep{jain2025livecodebench} (v5, collected 2024-08 through 2025-01), graded pass@1 by executing the official test cases.

\paragraph{LongBench.} The $16$ English tasks of LongBench~\citep{bai2024longbench}, spanning single-document QA (NarrativeQA, Qasper, MultiFieldQA-en), multi-document QA (HotpotQA, 2WikiMultihopQA, MuSiQue), summarization (GovReport, QMSum, MultiNews), few-shot learning (TREC, TriviaQA, SamSum), synthetic tasks (PassageCount, PassageRetrieval-en), and code completion (LCC, RepoBench-P).
We use these tasks for the prefill-time evaluation of query refinement in Sec.~\ref{sec:analysis}.

\subsection{Generation and evaluation protocol}

All generations are sampled with temperature $0.6$ and top-$p$ $0.95$.
For AIME, each problem is sampled $8$ times and we report the average pass@1;
MATH500 is generated once per problem, following~\citet{triattention2026}, and LiveCodeBench likewise.
We sample AIME $8$ times because it has only $30$ problems, whereas MATH500 ($500$ problems) and LiveCodeBench ($279$ problems) contain enough problems for a single generation each.
The maximum generation length is $32$K tokens for AIME and $16$K for MATH500 and LiveCodeBench.
During generation, the cache is compressed back to the target budget every $256$ decoded tokens.
The budget covers the entire cache: at each compression, KV pairs of both the input prompt and the generated tokens can be evicted.
A generation that reaches the maximum length without producing a final answer is scored as incorrect.
All numbers in this paper, including the uncompressed baseline, are produced by this single generation and scoring pipeline, so the comparison across methods is consistent.

\subsection{Baseline configurations}

All baselines are implemented following their official repositories with their originally recommended hyperparameters.
For all methods except BeaconKV, we use a compression interval of $256$ generated tokens, following~\citet{foresightkv2026}, so that they perform the same number of compression cycles over a generation.
BeaconKV~\citep{beaconkv2026} is run through its official implementation with its original ratio-based schedule, which lets the cache grow $1/7$ beyond the target budget $B$ and then evicts KV pairs to meet $B$.
TriAttention~\citep{triattention2026} additionally requires offline calibration statistics for each model: we use the files released in its official repository, and for models it does not cover we run the calibration ourselves following the same protocol.

\subsection{Experimental environment}

All methods are implemented in the HuggingFace Transformers library~\citep{wolf2020transformers} and run in bfloat16 on a single NVIDIA A6000 (48\,GB) GPU, with FlashAttention-2~\citep{flashattention2} as the attention backend.
Because eviction leaves each KV head with a different number of cached keys, decoding uses the variable-length FlashAttention kernel over the flattened cache.

\section{Extended Results}
\label{app:extresults}

\subsection{LongBench accuracy per task}
\label{app:longbench}

Table~\ref{tab:lb-all-90} reports detailed LongBench results for all compression methods on Llama-3.1-8B, Qwen2.5-7B, and Qwen3-14B under a $10\%$ cache budget.
Query refinement attains the best 16-task average on every model, with the largest gains on the few-shot tasks.

\begin{table}[H]
\centering
\caption{\textbf{LongBench per-task scores} ($10\%$ cache budget). Among compression methods, best results are in \textbf{bold} and second best are \underline{underlined}.}
\label{tab:lb-all-90}
\scriptsize
\setlength{\tabcolsep}{3pt}
\resizebox{\textwidth}{!}{%
\begin{tabular}{lccccccccccccccccc}
\toprule
Method & \multicolumn{3}{c}{Single-Doc QA} & \multicolumn{3}{c}{Multi-Doc QA} & \multicolumn{3}{c}{Summ.} & \multicolumn{3}{c}{Few-shot} & \multicolumn{2}{c}{Synth.} & \multicolumn{2}{c}{Code} & \\
\cmidrule(lr){2-4}\cmidrule(lr){5-7}\cmidrule(lr){8-10}\cmidrule(lr){11-13}\cmidrule(lr){14-15}\cmidrule(lr){16-17}
& NrtQA & Qasp & MFQA & HotQA & 2Wiki & MuSiQ & GovR & QMSum & MNews & TREC & TrivQA & SamS & PCnt & PRetr & LCC & RepoB & Avg \\
\midrule
\multicolumn{18}{l}{\textit{Llama-3.1-8B}} \\
No compression & 30.5 & 47.3 & 55.0 & 58.6 & 51.6 & 33.0 & 35.0 & 25.0 & 27.0 & 29.0 & 84.8 & 39.3 & 10.2 & 100.0 & 51.4 & 44.2 & 45.1 \\
SnapKV & \underline{30.9} & 37.6 & 52.7 & 56.8 & 45.7 & 27.8 & \underline{25.8} & \underline{23.9} & \underline{19.5} & \underline{46.5} & 78.5 & 39.5 & \underline{12.5} & \textbf{99.0} & 46.4 & \underline{50.1} & 43.3 \\
ChunkKV & 30.8 & \underline{40.1} & \textbf{56.2} & \textbf{57.8} & \underline{47.4} & \underline{30.4} & \underline{25.8} & 23.8 & 18.7 & 46.0 & \textbf{83.5} & \underline{39.7} & \textbf{14.5} & \textbf{99.0} & \textbf{47.8} & 49.8 & \underline{44.5} \\
\textbf{Query refinement (ours)} & \textbf{31.9} & \textbf{45.3} & \underline{54.2} & \underline{57.0} & \textbf{49.8} & \textbf{32.1} & \textbf{29.0} & \textbf{24.7} & \textbf{22.9} & \textbf{64.0} & \underline{82.5} & \textbf{42.0} & \underline{12.5} & \textbf{99.0} & \underline{47.5} & \textbf{52.2} & \textbf{46.7} \\
\midrule
\multicolumn{18}{l}{\textit{Qwen2.5-7B}} \\
No compression & 29.3 & 46.1 & 50.3 & 55.6 & 43.3 & 28.1 & 33.8 & 24.3 & 25.5 & 67.5 & 88.1 & 41.9 & 11.5 & 100.0 & 68.3 & 64.2 & 48.6 \\
SnapKV & \textbf{29.2} & \underline{35.8} & 44.9 & 49.3 & 32.1 & 22.6 & 27.1 & 23.5 & 17.2 & 45.5 & \textbf{87.8} & 41.6 & 7.0 & \underline{98.8} & 49.2 & \textbf{64.2} & 42.2 \\
ChunkKV & 28.4 & 35.6 & \textbf{50.9} & \textbf{52.7} & \underline{33.1} & \textbf{24.1} & \underline{27.5} & \underline{23.8} & \underline{17.6} & \underline{47.0} & 86.9 & \underline{42.0} & \underline{8.0} & 98.5 & \underline{50.3} & \underline{63.9} & \underline{43.2} \\
\textbf{Query refinement (ours)} & \underline{28.9} & \textbf{42.3} & \underline{49.9} & \underline{51.0} & \textbf{36.8} & \underline{24.0} & \textbf{29.0} & \textbf{24.0} & \textbf{20.8} & \textbf{65.0} & \underline{87.5} & \textbf{43.0} & \textbf{9.0} & \textbf{99.5} & \textbf{51.9} & 63.4 & \textbf{45.4} \\
\midrule
\multicolumn{18}{l}{\textit{Qwen3-14B}} \\
No compression & 30.2 & 44.2 & 52.4 & 62.1 & 56.1 & 32.9 & 32.6 & 24.3 & 24.7 & 70.0 & 89.6 & 42.1 & 9.2 & 99.4 & 68.2 & 65.7 & 50.2 \\
SnapKV & \textbf{31.3} & \underline{39.7} & 50.4 & \textbf{64.3} & \underline{49.5} & \textbf{35.6} & \underline{26.3} & \underline{24.2} & \underline{17.7} & \underline{67.2} & 89.9 & \underline{41.7} & \underline{6.8} & \underline{97.5} & \textbf{65.1} & \underline{66.5} & \underline{48.4} \\
ChunkKV & 28.1 & 37.9 & \textbf{50.7} & 62.5 & 47.7 & 34.5 & 25.4 & 23.6 & 16.8 & 62.5 & \underline{90.1} & 40.8 & 5.4 & 96.3 & 62.1 & 64.0 & 46.8 \\
\textbf{Query refinement (ours)} & \underline{30.9} & \textbf{41.9} & \underline{50.6} & \underline{62.9} & \textbf{54.4} & \underline{35.5} & \textbf{27.9} & \textbf{24.4} & \textbf{20.5} & \textbf{74.5} & \textbf{90.3} & \textbf{42.8} & \textbf{9.2} & \textbf{98.4} & \underline{64.7} & \textbf{66.6} & \textbf{49.7} \\
\bottomrule
\end{tabular}}
\end{table}

\subsection{Decoding-time accuracy across budgets}
\label{app:decoding-numbers}

Table~\ref{tab:dec-all} reports the accuracy behind Figure~\ref{fig:decoding} across cache budgets on AIME~2025, MATH500, and LiveCodeBench for Qwen3-1.7B, Qwen3-8B, and Qwen3-14B.
\method{} is the strongest compression method at every budget, benchmark, and model, and its advantage is particularly pronounced under tighter budgets.
At the largest budget, \method{} approaches the accuracy of the uncompressed model, and on LiveCodeBench it matches or exceeds that accuracy for two of the three models.

\begin{table}[H]
\centering
\caption{\textbf{Decoding-time accuracy across cache budgets} behind Figure~\ref{fig:decoding}.
AIME~2025 ($30$ problems) is the mean over $8$ seeds; MATH500 ($500$ problems) and LiveCodeBench (v5, $279$ problems, pass@1) are single generations.
Among compression methods, best results are in \textbf{bold} and second best are \underline{underlined}.}
\label{tab:dec-all}
\small
\setlength{\tabcolsep}{4pt}
\begin{tabular}{l cccc cccc cccc}
\toprule
& \multicolumn{4}{c}{Qwen3-1.7B} & \multicolumn{4}{c}{Qwen3-8B} & \multicolumn{4}{c}{Qwen3-14B} \\
\cmidrule(lr){2-5}\cmidrule(lr){6-9}\cmidrule(lr){10-13}
\midrule
\multicolumn{13}{l}{\textit{AIME 2025}} \\
Budget & $512$ & $1024$ & $2048$ & $3072$ & $512$ & $1024$ & $2048$ & $3072$ & $512$ & $1024$ & $2048$ & $3072$ \\
\cmidrule(lr){1-13}
No compression & \multicolumn{4}{c}{$35.8$} & \multicolumn{4}{c}{$67.1$} & \multicolumn{4}{c}{$71.2$} \\
SnapKV                    & 1.2 & 10.4 & 18.8 & 24.6 & 1.2 & 10.0 & 24.6 & 37.1 & 2.9 & 11.2 & 27.1 & 40.4 \\
R-KV                      & 2.1 & 5.8 & 16.3 & 22.9 & 4.6 & 11.7 & 26.2 & 36.2 & 5.8 & 16.3 & 30.4 & 46.7 \\
BeaconKV                  & 2.9 & 10.0 & \underline{25.0} & 33.8 & 6.7 & 15.0 & \underline{43.8} & \underline{59.6} & 9.2 & \underline{17.9} & \underline{55.4} & \underline{67.1} \\
TriAttention              & \underline{7.1} & \underline{12.9} & 24.2 & \underline{34.6} & \underline{7.5} & \underline{19.6} & 42.1 & 48.8 & \underline{10.4} & 16.2 & 40.4 & 55.4 \\
\textbf{\method{} (ours)} & \textbf{23.3} & \textbf{29.6} & \textbf{30.0} & \textbf{36.7} & \textbf{35.8} & \textbf{48.3} & \textbf{54.2} & \textbf{63.8} & \textbf{41.7} & \textbf{54.6} & \textbf{62.9} & \textbf{67.5} \\
\midrule
\multicolumn{13}{l}{\textit{MATH500}} \\
Budget & $64$ & $128$ & $256$ & $512$ & $64$ & $128$ & $256$ & $512$ & $64$ & $128$ & $256$ & $512$ \\
\cmidrule(lr){1-13}
No compression & \multicolumn{4}{c}{$80.8$} & \multicolumn{4}{c}{$89.2$} & \multicolumn{4}{c}{$90.8$} \\
SnapKV                    & 4.0 & 10.2 & 31.4 & 53.8 & 6.0 & 12.8 & 31.0 & 55.8 & 3.6 & 10.6 & 32.8 & 60.2 \\
R-KV                      & 3.4 & 13.0 & 34.4 & 52.6 & 5.0 & 15.0 & 30.4 & 61.6 & 4.6 & 15.6 & 45.0 & 66.2 \\
BeaconKV                  & 7.2 & 17.4 & 37.2 & 59.4 & 10.2 & 32.8 & 49.6 & 63.8 & 19.2 & 30.6 & 51.0 & 69.8 \\
TriAttention              & \underline{19.0} & \underline{40.0} & \underline{54.8} & \underline{65.0} & \underline{15.8} & \underline{34.2} & \underline{50.2} & \underline{66.2} & \underline{23.4} & \underline{46.4} & \underline{59.6} & \underline{70.6} \\
\textbf{\method{} (ours)} & \textbf{59.6} & \textbf{65.8} & \textbf{73.6} & \textbf{76.8} & \textbf{62.6} & \textbf{71.6} & \textbf{77.4} & \textbf{83.2} & \textbf{66.6} & \textbf{74.0} & \textbf{80.0} & \textbf{82.8} \\
\midrule
\multicolumn{13}{l}{\textit{LiveCodeBench}} \\
Budget & $512$ & $1024$ & $2048$ & $3072$ & $512$ & $1024$ & $2048$ & $3072$ & $512$ & $1024$ & $2048$ & $3072$ \\
\cmidrule(lr){1-13}
No compression & \multicolumn{4}{c}{$29.4$} & \multicolumn{4}{c}{$49.1$} & \multicolumn{4}{c}{$57.3$} \\
SnapKV                    & 6.5 & 12.2 & 19.0 & 27.6 & 7.9 & 17.9 & 35.5 & 39.1 & 12.9 & 23.3 & 38.7 & 50.5 \\
R-KV                      & 8.6 & 13.6 & 19.0 & 23.3 & 12.9 & 25.8 & 33.7 & 42.7 & 18.6 & 27.6 & 36.2 & 48.7 \\
BeaconKV                  & \underline{13.6} & \underline{19.0} & 23.7 & 28.3 & \underline{22.9} & \underline{32.6} & \underline{41.2} & \underline{48.0} & \underline{24.0} & \underline{35.8} & \underline{48.0} & \underline{55.6} \\
TriAttention              & 9.7 & 18.6 & \underline{26.2} & \underline{29.0} & 10.4 & 24.0 & 35.5 & 41.9 & 13.6 & 29.7 & 46.6 & 51.6 \\
\textbf{\method{} (ours)} & \textbf{20.8} & \textbf{23.7} & \textbf{26.9} & \textbf{31.5} & \textbf{38.0} & \textbf{44.4} & \textbf{47.7} & \textbf{49.8} & \textbf{43.0} & \textbf{49.5} & \textbf{52.7} & \textbf{55.9} \\
\bottomrule
\end{tabular}
\end{table}

\subsection{Results on additional models}
\label{app:additional}

We validate \method{} on two DeepSeek-R1-Distill models~\citep{deepseek2025r1}, Llama-8B and Qwen-7B, which are trained differently from the Qwen3 models evaluated in the main text.
Llama-8B is further built on a different base model family (Llama).
Table~\ref{tab:ds-all} reports the accuracy of both models across cache budgets on AIME~2025, MATH500, and LiveCodeBench against the same baselines as the main text.
\method{} achieves the best compression performance at nearly every budget, tying with TriAttention on AIME~2025 for Qwen-7B at $B{=}3072$ and trailing BeaconKV on MATH500 for Llama-8B at $B{=}512$, and its advantage is particularly pronounced under tighter budgets, reaching an $8.6$ to $41.0$ percentage-point gain over the strongest baseline at the smallest budget of each benchmark.
The pattern matches the Qwen3 results, showing that the gains of \method{} generalize across model families.

\begin{table}[H]
\centering
\caption{\textbf{DeepSeek-R1-Distill models across cache budgets.}
AIME~2025 ($30$ problems) is the mean over $8$ seeds; MATH500 ($500$ problems) and LiveCodeBench (v5, $279$ problems, pass@1) are single generations.
Among compression methods, best results are in \textbf{bold} and second best are \underline{underlined}.}
\label{tab:ds-all}
\small
\setlength{\tabcolsep}{5pt}
\begin{tabular}{l cccc cccc}
\toprule
& \multicolumn{4}{c}{Llama-8B} & \multicolumn{4}{c}{Qwen-7B} \\
\cmidrule(lr){2-5}\cmidrule(lr){6-9}
\midrule
\multicolumn{9}{l}{\textit{AIME 2025}} \\
Budget & $512$ & $1024$ & $2048$ & $3072$ & $512$ & $1024$ & $2048$ & $3072$ \\
\cmidrule(lr){1-9}
No compression & \multicolumn{4}{c}{$30.4$} & \multicolumn{4}{c}{$43.3$} \\
SnapKV                    & 5.8 & 14.2 & 21.2 & 26.2 & 7.5 & 20.4 & 29.2 & 35.0 \\
R-KV                      & 19.2 & 29.2 & 31.3 & \underline{35.8} & 11.7 & 24.2 & 30.4 & 33.3 \\
BeaconKV                  & 18.3 & \underline{30.0} & 31.2 & 34.2 & 16.7 & 22.9 & 32.5 & \underline{35.7} \\
TriAttention              & \underline{20.0} & 27.9 & \underline{32.9} & 31.2 & \underline{17.1} & \underline{27.1} & \underline{33.8} & \textbf{36.7} \\
\textbf{\method{} (ours)} & \textbf{32.1} & \textbf{32.9} & \textbf{35.0} & \textbf{37.5} & \textbf{28.3} & \textbf{29.2} & \textbf{35.4} & \textbf{36.7} \\
\midrule
\multicolumn{9}{l}{\textit{MATH500}} \\
Budget & $64$ & $128$ & $256$ & $512$ & $64$ & $128$ & $256$ & $512$ \\
\cmidrule(lr){1-9}
No compression & \multicolumn{4}{c}{$82.6$} & \multicolumn{4}{c}{$85.4$} \\
SnapKV                    & 8.8 & 20.4 & 42.2 & 63.4 & 8.0 & 19.4 & 42.0 & 65.0 \\
R-KV                      & 11.8 & 38.4 & 66.0 & 77.8 & 8.4 & 24.2 & 53.8 & 69.4 \\
BeaconKV                  & 30.4 & \underline{56.8} & \underline{74.8} & \textbf{81.2} & \underline{28.8} & \underline{54.2} & \underline{68.8} & \underline{79.6} \\
TriAttention              & \underline{33.4} & 52.0 & 68.4 & 76.4 & 25.2 & 52.0 & 68.4 & 78.2 \\
\textbf{\method{} (ours)} & \textbf{71.8} & \textbf{72.6} & \textbf{76.8} & \underline{80.6} & \textbf{69.8} & \textbf{76.4} & \textbf{82.6} & \textbf{83.0} \\
\midrule
\multicolumn{9}{l}{\textit{LiveCodeBench}} \\
Budget & $512$ & $1024$ & $2048$ & $3072$ & $512$ & $1024$ & $2048$ & $3072$ \\
\cmidrule(lr){1-9}
No compression & \multicolumn{4}{c}{$39.8$} & \multicolumn{4}{c}{$38.4$} \\
SnapKV                    & 11.5 & 17.9 & 30.5 & 31.9 & 8.2 & 15.1 & 23.7 & 28.7 \\
R-KV                      & 21.1 & 30.5 & \underline{38.4} & 35.5 & 11.5 & 21.1 & 33.0 & \underline{35.5} \\
BeaconKV                  & \underline{22.9} & \underline{31.5} & 37.3 & \underline{37.6} & \underline{16.1} & \underline{27.2} & 29.0 & 34.4 \\
TriAttention              & 12.2 & 25.4 & 36.2 & 35.8 & 10.0 & 24.4 & \underline{35.1} & 35.1 \\
\textbf{\method{} (ours)} & \textbf{31.5} & \textbf{31.9} & \textbf{38.7} & \textbf{39.4} & \textbf{29.4} & \textbf{29.7} & \textbf{39.1} & \textbf{39.8} \\
\bottomrule
\end{tabular}
\end{table}

\section{Ablations of Design Choices}
\label{app:design-ablations}

\paragraph{Layer-wise diversity selection.}
We extend the FIFO comparison of Sec.~\ref{sec:analysis} to MATH500 and LiveCodeBench.
Table~\ref{tab:pool-policy} shows that diversity selection is worth $+7.1$ points on AIME~2025, $+1.2$ on MATH500, and $+1.7$ on LiveCodeBench.
We conjecture that the gap is largest on AIME~2025 because its problems take far more decoding steps to solve;
a FIFO pool, which holds only the most recent window queries, is then more limited in extending retrieval coverage.

\begin{table}[H]
\centering
\caption{\textbf{Layer-wise diversity selection vs.\ FIFO pool} (Qwen3-8B, all other components fixed).
AIME~2025 is the mean over 8 seeds; MATH500 and LiveCodeBench are single generations.}
\label{tab:pool-policy}
\small
\begin{tabular}{l cc c}
\toprule
Benchmark & \method{} (ours) & FIFO pool & $\Delta$ \\
\midrule
AIME 2025 ($B{=}2048$)     & $54.2$ & $47.1$ & $+7.1$ \\
MATH500 ($B{=}128$)        & $71.6$ & $70.4$ & $+1.2$ \\
LiveCodeBench ($B{=}1024$) & $44.4$ & $42.7$ & $+1.7$ \\
\bottomrule
\end{tabular}
\end{table}

\paragraph{Single-KV restriction.}
In Sec.~\ref{sec:ablation} we attributed the gain of the single-KV restriction to the budget it leaves to the window queries, which can then retain more KV pairs from earlier reasoning steps.
We further ask whether one KV pair per question query is the right amount by letting each question query retain its top-$k$ KV pairs instead (Qwen3-8B; MATH500 with $B{=}128$, LiveCodeBench with $B{=}1024$).
On MATH500, accuracy decreases as $k$ grows, from $71.6$ at $k{=}1$ to $71.2$ at $k{=}2$ and $70.4$ at $k{=}3$, showing that the restriction is most effective when each question query keeps exactly one KV pair.
On LiveCodeBench, accuracy is flat across $k$ ($44.4$ at $k{=}1$ and $k{=}2$, $43.7$ at $k{=}3$).
Retaining more than one KV pair per question query does not improve accuracy on either benchmark (Table~\ref{tab:penalty-topk}).

\begin{table}[H]
\centering
\caption{\textbf{Relaxing the single-KV restriction to top-$k$} (Qwen3-8B). Each question query retains at most $k$ KV pairs, its highest-scoring ones; $k{=}1$ is the setting used in \method{}.}
\label{tab:penalty-topk}
\small
\begin{tabular}{l ccc}
\toprule
Benchmark & $k{=}1$ (ours) & $k{=}2$ & $k{=}3$ \\
\midrule
MATH500 ($B{=}128$)        & $\mathbf{71.6}$ & $71.2$ & $70.4$ \\
LiveCodeBench ($B{=}1024$) & $\mathbf{44.4}$ & $\mathbf{44.4}$ & $43.7$ \\
\bottomrule
\end{tabular}
\end{table}

\section{Details of the Query Enrichment Analysis}
\label{app:extanalysis}

\subsection{Query refinement: oracle KV recall}
\label{app:recall}

Given a budget ratio $\rho$, each method keeps $k=\lfloor\rho N\rfloor$ of the $N$ keys cached for the input context after prefill in each KV head.
For layer $\ell$ and KV head $h$, let $\mathcal{O}_{\ell,h}$ be the set of $k$ keys most attended during real decoding (the \emph{oracle} ``needed'' set: top-$k$ by the mean attention each key receives from the true decoding queries over the full KV), following the recall protocol of \citet{lookaheadqcache2025}, and $\mathcal{M}_{\ell,h}$ the set of $k$ keys a method keeps (its top-$k$ by importance).
We then measure
\begin{equation}
\mathrm{Recall}@k \;=\;
\frac{1}{LH}\sum_{\ell=1}^{L}\sum_{h=1}^{H}
\frac{\bigl|\,\mathcal{M}_{\ell,h}\,\cap\,\mathcal{O}_{\ell,h}\,\bigr|}{k},
\label{eq:recall}
\end{equation}
where $L$ and $H$ denote the numbers of layers and KV heads, respectively.
$\mathrm{Recall}@k=1.0$ means that the method retains every key in the oracle set $\mathcal{O}_{\ell,h}$, so a higher recall means that fewer oracle keys are evicted.

\subsection{Query reuse: critical KV retention across layers and KV heads}
\label{app:reuse-heatmap}

\begin{figure}[h]
\centering
\includegraphics[width=\textwidth]{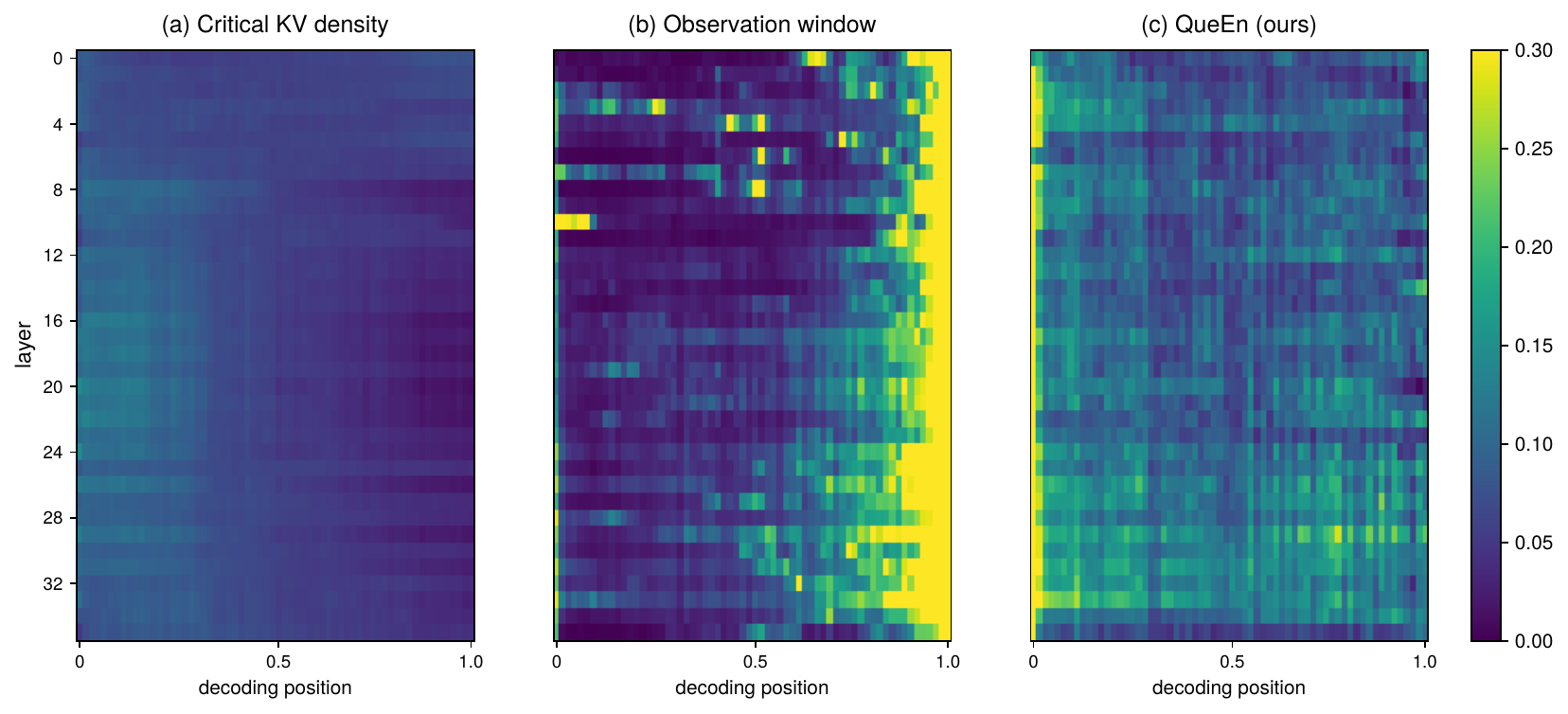}
\caption{\textbf{Across all $36$ layers, observation-window scoring retains critical KV mainly at the most recent positions, whereas \method{} retains it across all positions} (AIME~2025, Qwen3-8B, $B{=}2048$, $n{=}30$).
Rows correspond to layers and columns to $64$ decoding-position bins, with values averaged over KV heads.
All panels share the same color scale.
\textbf{(a)} Density of critical KV. \textbf{(b)} Critical KV retained under observation-window scoring. \textbf{(c)} Critical KV retained under \method.}
\label{fig:reuse-heatmap}
\end{figure}

To examine whether the retention gain in Figure~\ref{fig:qpool}b is consistent across layers, we repeat the measurement separately for each layer and KV head.
The metric is unchanged: the fraction of critical KV at each decoding position that remains in the cache after eviction.

Figure~\ref{fig:reuse-heatmap} presents the results for all $36$ layers of Qwen3-8B at a budget of $B{=}2048$, with decoding positions grouped into $64$ bins and values averaged over KV heads.
Panel~(a) shows the density of critical KV.
Panel~(b) shows that observation-window scoring retains critical KV mainly at the most recent positions in every layer, while critical KV at earlier positions is rarely retained.
Panel~(c) shows that \method{} does not exhibit this recency concentration and retains critical KV across all positions and layers.
Because this pattern holds in all $36$ layers, the coverage gain in Figure~\ref{fig:qpool}b is consistent across layers rather than confined to a few of them.

\begin{figure}[H]
\centering
\includegraphics[width=0.88\textwidth]{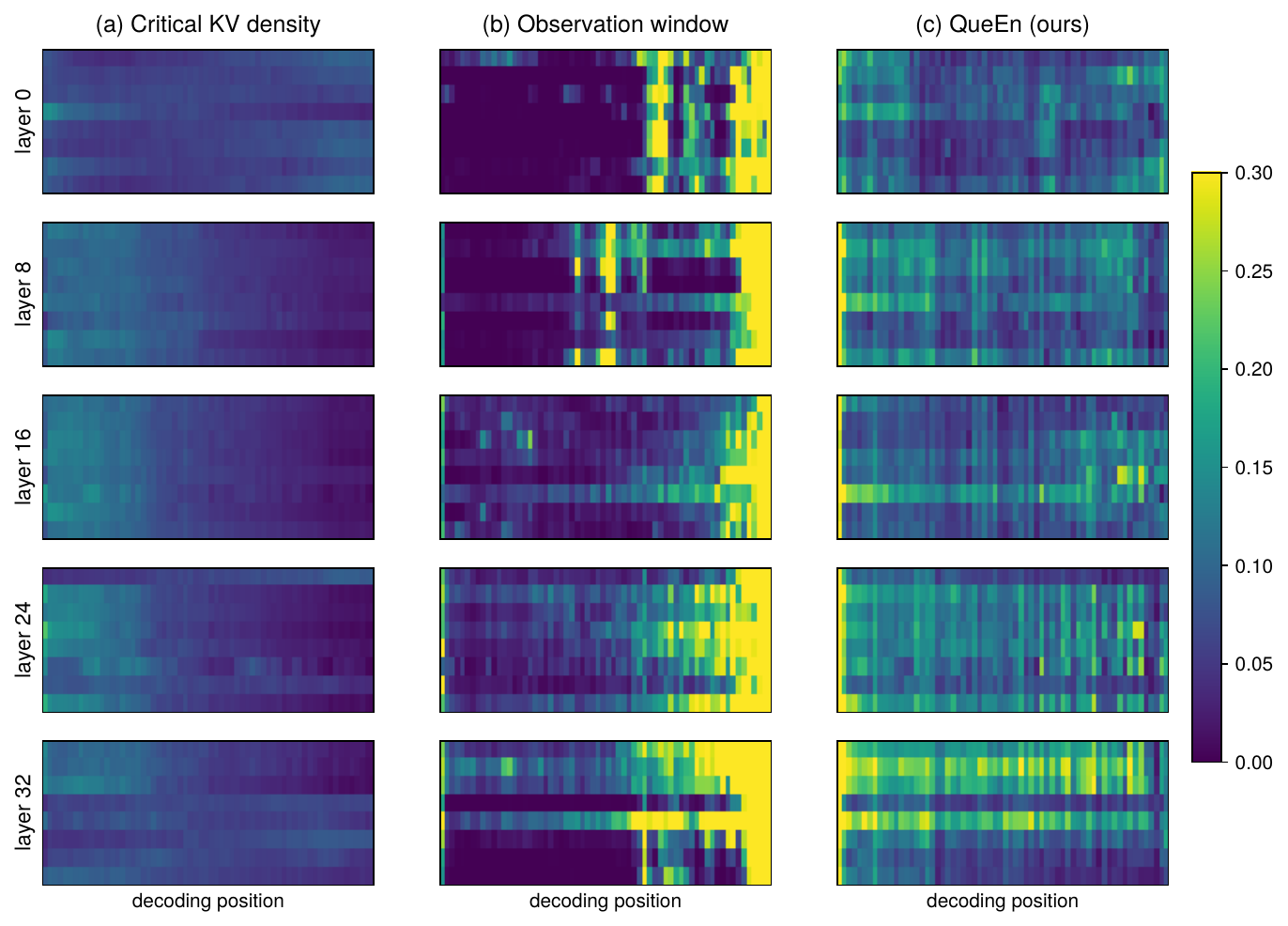}
\caption{\textbf{The same pattern holds at the KV-head level} (AIME~2025, Qwen3-8B, $B{=}2048$; layers $0$, $8$, $16$, $24$, and $32$). Rows are the $8$ KV heads of each layer; panels are as in Figure~\ref{fig:reuse-heatmap}.}
\label{fig:reuse-heatmap-heads}
\end{figure}

Retention also varies across the KV heads within a layer.
Figure~\ref{fig:reuse-heatmap-heads} presents the same measurement per KV head for five sampled layers, where the pattern of Figure~\ref{fig:reuse-heatmap} also holds at the head level: observation-window scoring retains critical KV mainly at recent positions, whereas \method{} retains it across positions.

\paragraph{Measurement details.}
Critical KV is defined as in Sec.~\ref{sec:analysis}: for each layer and KV head, we rank the cached keys by the maximum attention they receive from the decoding queries during generation with the full KV cache, and take the top $B$, where $B$ is the cache budget.
Using the attention scores recorded during that generation, we then replay eviction cycle by cycle for both methods, so that they score identical keys at every cycle and differ only in the scoring query: the most recent window for observation-window scoring, and the diversity-selected pool for \method{}.
As in Figure~\ref{fig:qpool}, \method{} here uses window-query reuse alone, without query refinement or question-query reuse, so that the comparison isolates the effect of reusing past-window queries.

\subsection{Query reuse: function-name case study}
\label{app:qual-name}

Table~\ref{tab:qrecall-example} shows an illustrative example, with both runs at the same budget (LiveCodeBench LeetCode, Qwen3-8B, $B{=}3072$).
In LeetCode problems, the prompt includes \emph{starter code}, a code template that fixes the class and function signature the solution must implement.
Here, the starter code requires \texttt{class Solution} to implement \texttt{def maxLength(self, nums: List[int]) -> int}.
Without question-query reuse, the scoring queries come only from recent windows, which reflect local reasoning steps rather than the global objective, so the KV pairs of the starter code can receive low scores and be evicted.
The model then hallucinates the function name as \texttt{longestProductEquivalentSubarray}, while implementing the same algorithm.
Since the official test cases call \texttt{maxLength}, which the generated code never defines, the submission fails every test even though the algorithm is correct.
With question-query reuse, the objective stays in the retrieval, so the KV pairs of the starter code are retained, the model reproduces the correct function name \texttt{maxLength}, and the same algorithm passes all test cases.
Similar hallucinations occur in other problems without question-query reuse (e.g., \texttt{countSubarrays} generated as \texttt{count\_subarrays}, and \texttt{maxGoodNumber} as \texttt{maximum\_binary\_number}).
This is reflected in the function-name reproduction rate, the fraction of problems whose generated code reproduces the function name specified in the problem: it rises from $37\%$ to $68\%$ with question-query reuse (Figure~\ref{fig:qrecall}b).

\begin{table}[H]
\centering
\caption{\textbf{Function-name hallucination without the question query}
(LiveCodeBench LeetCode, Qwen3-8B, $B{=}3072$).
The two solutions implement the same algorithm; only the signature differs.}
\label{tab:qrecall-example}
\scriptsize
\begin{tabular}{@{}l@{}}
\toprule
\textbf{Required (starter code)} \\
\texttt{class Solution:} \\
\texttt{~~~~def maxLength(self, nums: List[int]) -> int:} \\
\midrule
\textbf{Without question-query reuse} \quad (pass@1 $=0$) \\
\texttt{class Solution:} \\
\texttt{~~~~def longestProductEquivalentSubarray(self, nums: List[int]) -> int:} \\
\texttt{~~~~~~~~for i in range(n):} \\
\texttt{~~~~~~~~~~~~current\_gcd = math.gcd(current\_gcd, nums[j])} \\
\texttt{~~~~~~~~~~~~current\_lcm = (current\_lcm * nums[j]) // math.gcd(current\_lcm, nums[j])} \\
\midrule
\textbf{Full \method{}} \quad (pass@1 $=1$) \\
\texttt{class Solution:} \\
\texttt{~~~~def maxLength(self, nums: List[int]) -> int:} \\
\texttt{~~~~~~~~for i in range(n):} \\
\texttt{~~~~~~~~~~~~current\_gcd = math.gcd(current\_gcd, nums[j])} \\
\texttt{~~~~~~~~~~~~current\_lcm = (current\_lcm * nums[j]) // math.gcd(current\_lcm, nums[j])} \\
\bottomrule
\end{tabular}
\end{table}

\section{Efficiency Details}
\label{app:efficiency}

This section describes the measurement setup and reports the memory and latency analyses behind Table~\ref{tab:eff}, together with prefill-time efficiency results.
Unless otherwise noted, all measurements use Qwen3-8B with a $256$-token input, a $16{,}384$-token decode, a cache budget of $B{=}3072$, and a compression interval of $256$ on a single A6000 GPU.
We denote the batch size by $b$ to distinguish it from the cache budget $B$.
We measure the maximum batch size as the largest $b$ for which the full $16{,}384$-token decode completes, and confirm that running with $b{+}1$ exceeds the GPU memory.

\subsection{Batch-scalable reuse scheduling: memory and latency of tiled scoring}
\label{app:scoring-tiling}

Computing the importance scores (Sec.~\ref{subsubsec:cross_reuse}) directly materializes an attention-score tensor of shape $[b, H, Q, N_k]$, where $H$ is the number of attention heads, $Q$ is the number of pooled query vectors, and $N_k$ is the number of cached keys, so its peak memory grows linearly with $Q$.
Batch-scalable reuse scheduling (Sec.~\ref{sec:method:pool}) instead processes the queries in tiles of $64$, in the style of FlashAttention~\citep{flashattention}, and updates a running maximum for each key, so the full tensor is never stored.
The tiled computation is exact: the maximum over all pooled queries equals the maximum of the per-tile maxima, so the scores are identical to those of the materialized computation.

We profile the scoring step alone and report its peak memory as the number of pooled query vectors $Q$ grows (Qwen3-8B: $b{=}16$, $N_k{=}3072$, head dimension $d{=}128$; Table~\ref{tab:app-tiled-scoring}).
The values in the \emph{Materialized} and \emph{Tiled} columns are measured, not estimated from tensor shapes.

\begin{table}[H]
\centering
\caption{\textbf{Peak scoring memory with and without query tiling}
(Qwen3-8B, batch size $16$, $3072$ cached keys).
\emph{Materialized} forms the full attention matrix over all pooled queries, whereas \emph{Tiled} processes them in tiles of $64$.}
\label{tab:app-tiled-scoring}
\small
\begin{tabular}{r ccc}
\toprule
\# pooled queries & Materialized (GB) & Tiled (GB) & Reduction (GB) \\
\midrule
512  & 2.14  & 0.33 & 1.8 \\
1024 & 4.17  & 0.35 & 3.8 \\
2048 & 8.23  & 0.38 & 7.8 \\
4096 & 16.35 & 0.45 & 15.9 \\
8192 & 32.59 & 0.58 & 32.0 \\
\bottomrule
\end{tabular}
\end{table}

The materialized computation stores the full attention-score tensor $[b, H, Q, N_k]$, so its memory doubles as $Q$ doubles.
The tiled computation holds at most one tile of $64$ queries at a time, reducing this tensor to $[b, H, 64, N_k]$, and keeps only the resulting maximum per cached key, $[b, H_{kv}, N_k]$, where $H_{kv}$ is the number of KV heads, since the attention heads in a group share the same cached keys.
The tiled memory still grows slightly, from $0.33$ to $0.58$\,GB, because the queries of the layer being scored, $[b, H, Q, d]$, are held in GPU memory, while the pools of the other layers remain in pinned host memory.
Most of the pool stays in host memory: at $Q{=}512$ it occupies $151$\,MB per sequence, a third of the $453$\,MB the cache holds at $B{=}3072$, but only the layer being scored, $4.2$\,MB per sequence, is on the GPU at any time, at the transfer cost reported in Appendix~\ref{app:reuse-latency}.
The memory saved by tiling, shown in the last column, grows with the number of pooled queries, from $1.8$\,GB at $512$ pooled queries to $32$\,GB at $8192$, so a large query pool can be used at large batch sizes without exceeding GPU memory.

\paragraph{Choice of tile width.}
We evaluate tile widths from $16$ to $256$.
As shown in Table~\ref{tab:app-tile-width}, width $64$ attains the lowest latency for every number of pooled queries, with width $32$ matching it at $512$.
As in FlashAttention~\citep{flashattention}, the tile width trades off the number of times the cached keys are streamed into on-chip memory against the shared memory each tile requires.
Narrower tiles split the pooled queries into more tiles, and each tile streams the cached keys from GPU memory into on-chip memory again, so width $16$ is up to $1.74\times$ slower than width $64$.
Beyond width $64$, widening the tiles no longer reduces the latency: width $128$ is slower by $1.10$ to $1.18\times$, and width $256$ exceeds the shared-memory capacity of the kernel.
We therefore adopt a width of $64$ in all experiments.

\begin{table}[H]
\centering
\caption{\textbf{A tile width of $64$ attains the lowest scoring latency} (Qwen3-8B).
Latencies are relative to tile width $64$ (\textbf{bold}); N/A marks widths the kernel cannot launch.}
\label{tab:app-tile-width}
\small
\setlength{\tabcolsep}{8pt}
\begin{tabular}{r ccccc}
\toprule
& \multicolumn{5}{c}{Tile width} \\
\cmidrule(lr){2-6}
\# pooled queries & $16$ & $32$ & $\mathbf{64}$ & $128$ & $256$ \\
\midrule
$512$  & $1.19\times$ & $1.00\times$ & $\mathbf{1.00\times}$ & $1.10\times$ & N/A \\
$1024$ & $1.35\times$ & $1.06\times$ & $\mathbf{1.00\times}$ & $1.18\times$ & N/A \\
$2048$ & $1.74\times$ & $1.06\times$ & $\mathbf{1.00\times}$ & $1.17\times$ & N/A \\
\bottomrule
\end{tabular}
\end{table}

\subsection{Throughput: isolating the effect of the larger batch}
\label{app:iso-batch}

Table~\ref{tab:eff} reports each method at its own maximum batch size, so the throughput advantage of \method{} over TriAttention combines two effects: the larger batch \method{} can serve and the speed of its decoding loop.
To isolate the second, we measure both methods at the same batch size, the maximum TriAttention supports ($b{=}21$), under the setup of Appendix~\ref{app:efficiency} (Table~\ref{tab:app-iso-batch}).

At this batch size, \method{} attains $360.9$ tok/s against $234.9$ tok/s for TriAttention, a $1.54\times$ improvement, so the gain does not stem from the larger batch alone.
The peak memory is also lower, $30.27$ against $47.42$\,GB, and this margin allows \method{} to scale to $b{=}46$, where it attains $523.7$ tok/s.
Compression also lowers the cost of each decoding step: \method{}$^\dagger$ serves a smaller batch than Full-KV ($10$ against $13$) yet reaches $178.4$ against $122$ tok/s, because each of its decoding steps attends to at most $B{+}256$ cached keys, whereas Full-KV attends to the entire cache, which grows to $16{,}640$ tokens.
All measurements use a HuggingFace Transformers stack rather than an optimized serving framework; we expect the same relative trends under systems such as vLLM~\citep{kwon2023vllm}, since query enrichment is orthogonal to the attention kernel.

\begin{table}[H]
\centering
\caption{\textbf{Throughput and peak memory by batch size} (Qwen3-8B, cache budget $B{=}3072$).
The batch sizes $b{=}13$, $b{=}21$, and $b{=}46$ are the largest that Full-KV, TriAttention, and \method{} can serve, respectively.
$\dagger$ denotes \method{} without batch-scalable reuse scheduling, whose largest batch is $b{=}10$.}
\label{tab:app-iso-batch}
\small
\setlength{\tabcolsep}{4pt}
\resizebox{\textwidth}{!}{%
\begin{tabular}{l ccccc}
\toprule
 & Full-KV ($b{=}13$) & TriAttn. ($b{=}21$) & \method{}$^\dagger$ ($b{=}10$) & \method{} ($b{=}21$) & \method{} ($b{=}46$) \\
\midrule
Throughput (tok/s)     & $122$   & $234.9$ & $178.4$ & $\mathbf{360.9}$ & $523.7$ \\
Peak memory (GB)       & $48.74$ & $47.42$ & $45.12$ & $\mathbf{30.27}$ & $46.83$ \\
\bottomrule
\end{tabular}}
\end{table}

\subsection{Compression peak memory: extended analysis of the servable batch}
\label{app:peak-batch}

At a fixed budget, \method{} and TriAttention store the same amount of KV cache, so the difference in maximum batch size in Table~\ref{tab:eff} arises from the temporary memory used \emph{during} compression.
The measured peak memory grows linearly with the batch size $b$ (Table~\ref{tab:app-peak-batch}), and the KV cache accounts for $0.453$\,GB of the slope for both methods.

\begin{table}[H]
\centering
\caption{\textbf{Peak memory during compression by batch size} (Qwen3-8B, $B{=}3072$).
The slope is the memory added by each unit of batch size, of which $0.453$\,GB is the KV cache, the same for both methods.}
\label{tab:app-peak-batch}
\small
\begin{tabular}{l cccc c}
\toprule
Peak memory (GB) & $b{=}4$ & $b{=}8$ & $b{=}12$ & $b{=}16$ & Slope (GB per batch unit) \\
\midrule
\method{}     & 18.88 & 21.36 & 23.83 & 26.30 & \textbf{0.618} \\
TriAttention  & 22.30 & 28.19 & 34.09 & 39.99 & 1.474 \\
\bottomrule
\end{tabular}
\end{table}

The rest of the slope is the temporary memory for compression, $0.165$\,GB for \method{} against $1.021$\,GB for TriAttention, a $6.2\times$ difference that lets \method{} serve a larger batch.
The smaller temporary memory of \method{} results from the tiled scoring of batch-scalable reuse scheduling (Appendix~\ref{app:scoring-tiling}).
Because \method{} never materializes the $[b, H, Q, N_k]$ attention-score tensor, scoring contributes only a single tile, $[b, H, 64, N_k]$, to the peak instead of the full score tensor.

\subsection{Per-compression latency: isolating the cost of query reuse}
\label{app:reuse-latency}

To measure the latency overhead of query reuse in one compression cycle, we compare two configurations that differ only in reuse (Qwen3-8B, batch size $b{=}1$, budget $B{=}1024$, $256$-token question).
Table~\ref{tab:app-reuse-latency} reports the measured latency breakdown behind the $13\%$ overhead reported in Sec.~\ref{sec:eff-robust}.
Without query reuse, scoring uses only the current window, $E{=}32$ query vectors.
With reuse, it uses the $S{=}8$ pooled windows ($8\times32$) together with the question query ($256$ tokens), for a total of $512$.
Even so, the end-to-end latency of one compression cycle increases only from $130.0$ to $146.9$\,ms, or about $13\%$.
The increase comes from fetching the offloaded queries ($+9.7$\,ms) and from the tiled scoring of the pooled queries ($+7.8$\,ms), while query refinement and cache rebuild are unchanged.
Cache rebuild denotes applying the eviction: the surviving KV pairs are gathered into a new contiguous cache and the per-head offsets are recomputed, which costs the same in both configurations because they evict to the same budget.
Timing the stages separately requires a device synchronization after each one, so the four stages sum slightly above the end-to-end total.

\begin{table}[H]
\centering
\caption{\textbf{Per-compression latency with and without query reuse} (Qwen3-8B, batch size $b{=}1$, budget $B{=}1024$, $256$-token question).}
\label{tab:app-reuse-latency}
\small
\begin{tabular}{l ccc}
\toprule
Latency (ms) & \method{} & w/o query reuse & $\Delta$ \\
\midrule
Query refinement & 61.5 & 61.4 & $+0.1$ \\
Scoring          & 40.9 & 33.1 & $+7.8$ \\
Cache rebuild     & 49.8 & 49.6 & $+0.2$ \\
Query fetching   & 10.3 & \phantom{0}0.6 & $+9.7$ \\
\midrule
End-to-end total & \textbf{146.9} & \textbf{130.0} & $+16.9$ \\
Query vectors & 512 & 32 & $16\times$ \\
\bottomrule
\end{tabular}
\end{table}

\subsection{Prefill-time efficiency}
\label{app:prefill-efficiency}

Prefill-time compression applies only query refinement: after prefill, the last $E{=}32$ tokens are encoded again to obtain refined scoring queries, the cache is compressed once, and decoding proceeds on the compressed cache.
Table~\ref{tab:prefill-eff} reports results in a long-input setting.
Compressing the cache right after prefill increases the maximum batch size from $8$ to $72$ and the throughput by $7.0\times$ over full KV.
\begin{table}[H]
\centering
\caption{\textbf{Prefill-time efficiency of query refinement} (Qwen3-8B, an $8{,}192$-token prefill, a $256$-token decode, $10\%$ cache budget).}
\label{tab:prefill-eff}
\small
\begin{tabular}{lcc}
\toprule
 & Full-KV & \textbf{Query refinement (ours)} \\
\midrule
Max batch                  & 8     & \textbf{72} \\
Throughput (tok/s)         & 110.3 & \textbf{771.1} \\
\midrule
Speedup                    & \multicolumn{2}{c}{$\mathbf{7.0\times}$} \\
\bottomrule
\end{tabular}
\end{table}

\section{Comparison with BeaconKV}
\label{app:beaconkv}

BeaconKV~\citep{beaconkv2026} is the closest prior work to \method{}: both score the cache with queries from earlier positions of the sequence.
BeaconKV builds $16$ beacon queries from past queries so that they stand in for future global queries.
\method{} instead uses past queries to score the current cache and judge importance with respect to past reasoning contexts and the global reasoning objective.
The purposes differ, but both retain past queries and score the cache with them.
Our contribution is not scoring with historical queries itself, but the construction of \emph{refined} scoring queries and an execution scheme that makes scoring with far more of them practical: under the setup of Appendix~\ref{app:efficiency}, \method{} scores with $512$ queries where BeaconKV uses $32$ per head.
We describe the main differences between \method{} and BeaconKV below.



\paragraph{Scaling the reused queries.}
BeaconKV keeps $16$ beacon query vectors per attention head and adds $16$ queries from the recent window, scoring the cache with $32$ queries in total.
This small query set keeps the scoring cost low, but makes increasing the number of reused queries costly.
Each additional reused query occupies GPU memory, and at eviction the scoring step materializes the full attention matrix between all reused queries and the cache, so both memory and attention computation grow with the number of queries.
When many sequences in a batch are compressed together, this growth raises the peak GPU memory and consequently limits throughput.
\method overcomes this limitation with batch-scalable reuse scheduling (Sec.~\ref{sec:method:pool}).
The pool is kept in host memory rather than on the GPU, fetched only when scoring takes place, and processed in tiles, so that only one tile's attention matrix resides on the GPU regardless of the pool size.
This allows \method to reuse many more queries than BeaconKV while still supporting efficient serving.


\paragraph{Query refinement.}
BeaconKV scores the cache with its $16$ beacon queries and $16$ recent-window queries.
\method instead refines the observation-window and question queries, aiming to overcome the restricted query encoding that limits these queries when they are used to score the cache.
Our ablation shows that, under repeated compression during decoding, the effect of refinement is amplified when it is combined with reuse: refinement alone adds $0.6$ and $1.8$ points on MATH500 and LiveCodeBench, but $9.2$ and $9.6$ points when combined with reuse (Table~\ref{tab:ablation}).
We attribute this difference to reuse: refinement then improves the representation of every query the pool retains, not only that of the current-window query.


\paragraph{Retaining the global reasoning objective.}
BeaconKV uses its beacon queries to look beyond the recent context and preserve the KV pairs that future queries revisit.
\method additionally places the question query in the reusable pool alongside the window queries, so that scoring reflects not only the importance of KV pairs to local reasoning steps but also the global reasoning objective throughout decoding.
This mitigates the eviction of function-name tokens that the answer must reproduce (Sec.~\ref{sec:analysis}, Fig.~\ref{fig:qrecall}), and we conjecture that it also contributes to alleviating the decoding-length inflation under compression (Fig.~\ref{fig:length-inflation-acc}).




\paragraph{Cost of query selection and maintenance.}
BeaconKV maintains $16$ individual query vectors per head as beacons and selects geometrically distinct ones with continual FPS.
As new queries are generated during decoding, FPS runs on every head every $16$ decoding steps to update the beacons, regardless of when eviction occurs.
Because the FPS schedule is independent of the compression schedule, FPS can run multiple times within a single compression cycle, incurring overhead separate from the cost of compression itself.
On the released implementation, FPS accounts for $95\%$ of BeaconKV's overhead, making its per-step overhead the largest among the compared methods (Table~\ref{tab:app-beacon-fps-cost}).

In contrast, \method uses the observation window as the unit of reuse.
Diversity selection operates on the mean vectors of at most $S{+}1{=}9$ window queries (Eq.~\ref{eq:redundancy}), so its cost depends on the number of windows the pool can hold ($S{=}8$) rather than on the number of window-query tokens ($9{\times}32$), and it runs only once per layer in each compression cycle.

This difference is reflected in serving throughput (Table~\ref{tab:app-beacon-throughput}).
BeaconKV, whose scoring involves only $32$ queries per head, supports a larger maximum batch than \method ($56$ vs.\ $46$).
However, owing to the latency of query selection described above, its throughput remains lower than that of \method despite the larger batch ($367.8$ vs.\ $523.7$ tok/s), and the gap widens at the same batch size of $46$ ($347.4$ vs.\ $523.7$ tok/s).

\begin{table}[H]
\centering
\caption{\textbf{Continual FPS dominates BeaconKV's compression overhead}
(Qwen3-8B, $B{=}1024$, $b{=}1$, $4{,}096$ decoding steps, excluding the decoding forward pass; BeaconKV in its released configuration).
FPS runs $9{,}864$ times across the $36$ layers while eviction runs $21$ times, so $1.94$ of BeaconKV's $2.06$\,ms is continual FPS.}
\label{tab:app-beacon-fps-cost}
\small
\setlength{\tabcolsep}{6pt}
\begin{tabular}{l c}
\toprule
Method & Overhead per decoding step (ms) \\
\midrule
TriAttention & $1.26$ \\
BeaconKV     & $2.06$ \\
\method{}    & $\mathbf{0.82}$ \\
\bottomrule
\end{tabular}
\end{table}

\begin{table}[H]
\centering
\caption{\textbf{Maximum batch and throughput against BeaconKV} (Qwen3-8B, $256$-token input, $16{,}384$-token decode, $B{=}3072$).
Each maximum batch is verified as in Appendix~\ref{app:efficiency}; BeaconKV runs on its original schedule.}
\label{tab:app-beacon-throughput}
\small
\setlength{\tabcolsep}{6pt}
\begin{tabular}{l cccc}
\toprule
 & Full-KV & TriAttn. & BeaconKV & \method{} \\
\midrule
Max batch $b$                          & $13$  & $21$    & $\mathbf{56}$ & $46$ \\
Throughput at max batch (tok/s)        & $122$ & $234.9$ & $367.8$ & $\mathbf{523.7}$ \\
Throughput at $b{=}46$ (tok/s)         & --    & --      & $347.4$ & $\mathbf{523.7}$ \\
\bottomrule
\end{tabular}
\end{table}

\section{Limitations and Future Work}
\label{app:limitations}

While \method{} improves both accuracy and efficiency, two aspects remain open.
First, query refinement requires an additional forward over the window, which adds to the cost of every compression cycle.
A lightweight module trained to predict the refined queries from the window representations would remove this forward and further improve efficiency.
Second, query reuse is confined to decoding time: at prefill, the queries of the input tokens are discarded rather than pooled.
Reusing them, or predicting the queries of future decoding steps, is a natural direction for future work.

\end{document}